\documentclass{amsart}

\title[Degenerate Prym theta functions and the regularity of BKP solitons]
{Degenerate Prym theta functions and the regularity of BKP solitons}

\author{Shilong Huang$^{a,b}$, Guangfu Han$^a$, and Chuanzhong Li$^a$}
\date{\today}
\address{$^A$ College of Mathematics and Systems Science, Shandong University of Science and Technology, Qingdao, 266590, China}
\email{hgf0213@163.com, lichuanzhong@sdust.edu.cn}
\address{$^B$ School of Mathematics, Sichuan University, Chengdu, 610065, China}
\email{shilonghhqu@163.com}
\subjclass[2000]{}

\usepackage{url}
\usepackage{color}
\usepackage{rotating}
\newcommand{\rotxc}[1]{\begin{sideways}#1\end{sideways}}
\newcommand{\invert}[1]{\rotxc{\rotxc{#1}}}

\def\Le{\hbox{\invert{$\Gamma$}}}
\countdef\x=23
\countdef\y=24
\countdef\z=25
\countdef\t=26

\def\tbox(#1,#2)#3{
\x=#1 \y=#2
\multiply\x by 12
\multiply\y by 12
\z=\x \t=\y
\advance\z by 12
\advance\t by 12
\psline(\x,\y)(\x,\t)(\z,\t)(\z,\y)(\x,\y)
\advance\x by 6
\advance\y by 6
\rput(\x,\y){{\bf #3}}}

  \usepackage{paralist}
  \usepackage{graphics} 
  \usepackage{epsfig} 
\usepackage{graphicx}
\usepackage{epstopdf}
\usepackage{subfigure}
\usepackage{array}

\usepackage{float}
\usepackage{caption}
\usepackage{CJK}

\usepackage{amssymb}
\usepackage{graphicx}
\usepackage{epstopdf}
\usepackage{amscd}
\usepackage{appendix}
\usepackage{graphics}
\usepackage{tikz}
\usepackage{mathdots}
\def\proof{\par{\it Proof}. \ignorespaces}
\def\endproof{{\ \vbox{\hrule\hbox{%
     \vrule height1.3ex\hskip0.8ex\vrule}\hrule }}\par}

\theoremstyle{definition}

\theoremstyle{remark}

\numberwithin{equation}{section}

\let\trueint=\int
\let\truesum=\sum
\def\int{\mathop{\textstyle\trueint}\limits}
\def\sum{\mathop{\textstyle\truesum}\limits}
\let\<=\langle
\let\>=\rangle

\def\t{\mathbf{t}}
\def\0{\mathbf{0}}

\def\edge{\ar@{-}}
\def\dedge{\ar@{.}}

\usepackage{amsmath, amsthm, amssymb, amsbsy,amsfonts,amscd}
\usepackage[mathscr]{eucal}
\usepackage{epsfig}
\usepackage{young}
\newtheorem{theorem}{Theorem}[section]

\newtheorem{definition}[theorem]{Definition}
\newtheorem{proposition}[theorem]{Proposition}
\newtheorem{lemma}[theorem]{Lemma}

\newtheorem{example}[theorem]{Example}
\newtheorem{corollary}[theorem]{Corollary}

\newtheorem{remark}[theorem]{Remark}

\usepackage{amsfonts}
\usepackage{xy}
\usepackage{amssymb}
\usepackage{amsmath}

\newcommand{\thmrefer}[1]{\renewcommand\thetheorem
  {\protect\ref{#1}}\addtocounter{theorem}{-1}}

\xyoption{all}
\CompileMatrices

\begin{document}

\begin{abstract}
Real soliton solutions of the KP equation are regular if and only if they arise from the totally nonnegative Grassmannian. Kodama expressed the $\tau$-functions of these regular solitons in terms of Riemann theta functions on singular curves and noted that Prym theta functions on double coverings of such curves give Hirota-type BKP solitons with disjoint spectral pairs. More generally, for real spectral parameters with $q_1^2>\cdots>q_M^2>0$, a BKP soliton $\tau$-function has an expansion in terms of the principal Pfaffians of a real skew-symmetric matrix, and nonnegativity of these Pfaffians ensures regularity.

In this paper, we show that this condition is also necessary for $\tau$ to be positive for all values of the first $M$ odd time variables. For the BKP equation with $(t_1,t_3,t_5)\in\mathbb{R}^3$, however, necessity already fails at $M=4$ for an open set of positive spectral parameters. We also recover the general Pfaffian expansion by further degenerating Prym theta functions so that distinct spectral pairs may share a parameter. In addition, we give a vertex operator representation of the same $\tau$-functions and a non-crossing criterion for products of these operators to preserve Pfaffian nonnegativity. Finally, under this nonnegativity condition, we use Wick relations to construct weighted layered polygons that recover all principal Pfaffians and identify the nonzero terms in the expansion.
\end{abstract}

\maketitle

\tableofcontents

\section{Introduction}\label{sec:1}

It is well known that real and regular soliton solutions of the Kadomtsev--Petviashvili (KP) equation are classified in terms of the totally nonnegative Grassmannian (see e.g.~\cite{KW:13,KW:14}), whose positroid cells are indexed by Postnikov's $\Le$-diagrams~\cite{P:06}. In particular, for generic real spectral parameters, a KP soliton is regular for all $(t_1,t_2,t_3)\in\mathbb{R}^3$ if and only if its nonzero Pl\"ucker coordinates all have the same sign~\cite[Theorem~12.1]{KW:13}. It is also known that quasi-periodic solutions of the KP equation can be expressed in terms of Riemann theta functions on smooth algebraic curves. When the curve degenerates to a rational curve with ordinary double points, a suitably shifted theta function has a finite exponential limit (see e.g.~\cite{F:73,Mu:84}). As shown in~\cite{K:24}, real and regular KP soliton $\tau$-functions can be obtained by further degeneration of this finite sum, referred to there as the $M$-theta function, with phases and limiting periods given explicitly in terms of the soliton data.

The B-type Kadomtsev--Petviashvili (BKP) equation has the Hirota bilinear form~\cite{H:04}
\[
 \bigl(D_1^6-5D_1^3D_3-5D_3^2+9D_1D_5\bigr)\tau\cdot\tau=0,
\]
where $D_j$ denotes the Hirota derivative with respect to $t_j$. BKP solitons admit Pfaffian $\tau$-functions~\cite{DJKM:1982,DJKM:1982IV,H:04,Hi:89a}. For quasi-periodic BKP solutions, Prym theta functions on double coverings of algebraic curves play the role of Riemann theta functions in the KP construction~\cite{DJKM:1982V}. In the singular limit, a suitably shifted Prym theta function reduces to a finite exponential sum called the Prym $M$-theta function~\cite[Section~2.2]{K:24}. For disjoint spectral pairs, Kodama~\cite[Remarks~2.3 and~3.13]{K:24} expressed this sum in terms of vertex operators and in canonical Pfaffian form, which gives the Hirota-type BKP soliton $\tau$-function.

More generally, for real spectral parameters ordered as $q_1^2>\cdots>q_M^2>0$, a BKP soliton $\tau$-function admits an expansion in terms of the principal Pfaffians of a real skew-symmetric matrix $\mathcal B$. Under this ordering, the coefficient of each exponential term is a positive multiple of the corresponding principal Pfaffian of $\mathcal B$. We call $\mathcal B$ totally nonnegative in the Pfaffian sense (TNNP) if all its principal Pfaffians are nonnegative. Since the constant term is $1$, the TNNP condition ensures $\tau>0$ and thus regularity of the solution. In view of the KP classification, it is natural to ask whether this condition is also necessary. In this paper, we prove that it is indeed necessary for the $\tau$-function to be positive for all values of the first $M$ odd time variables. For the BKP equation with $(t_1,t_3,t_5)\in\mathbb{R}^3$, however, \emph{necessity already fails at $M=4$} for a fixed matrix $\mathcal B$ and an open set of positive spectral parameters.

We next show how the principal Pfaffian expansion arises from a further degeneration of the Prym $M$-theta function associated with Hirota-type solutions. Here, distinct spectral pairs may share a parameter, and the Prym periods enter through pairwise factors given by products of two cross-ratios, called B-type cross-ratios. In the limit, a B-type cross-ratio vanishes when the two pairs share an index and is negative precisely when disjoint pairs cross in the ordering $q_1^2>\cdots>q_M^2>0$, producing the Pfaffian pairing signs. Unlike the KP cross-ratio, it can also equal $1$ for disjoint real pairs, allowing regular BKP line solitons to interact with \emph{zero phase shift} (see Remark~\ref{rem:B-cross-ratio-phase-shift}). From $\mathcal B$ and the spectral parameters, we also construct a BKP vertex operator $V[\mathcal B]$. As one of our main results (Theorem~\ref{thm:main}), we give an explicit correspondence between the principal Pfaffian expansion, the degenerate Prym $M$-theta function, and this vertex operator construction. Moreover, we give a \emph{non-crossing} criterion for products of such operators to preserve the TNNP property.

Finally, when $\mathcal B$ is TNNP, we use the four-point Wick relation~\cite{Kn:96} to construct weighted \emph{layered polygons}. The layers reflect how the Wick relation links principal Pfaffians of different even orders, whereas the three-term Pl\"ucker relation for KP involves coordinates of a single order~\cite{KW:13}. From the entries of a given matrix $\mathcal B$, the construction recovers all principal Pfaffians and determines its Pfaffian support, i.e., the family of even index sets corresponding to the nonzero terms in the expansion (Theorem~\ref{thm:s5-recovery}). A six-index counterexample shows that the support conditions imposed by individual Wick identities are insufficient for realizability (Proposition~\ref{prop:s5-wick-obstruction}).

The paper is organized as follows. In Section~\ref{sec:2}, we review the singular limit of the Riemann theta function following Mumford~\cite{Mu:84}. We recall
the resulting $M$-theta function and its Prym analogue, and give cross-ratio formulas for the limiting off-diagonal periods.
In Section~\ref{sec:3}, we recall the Pfaffian construction of BKP solitons and the principal Pfaffian expansion of the $\tau$-function. We show that positivity of $\tau$ for all values of the first $M$ odd time variables forces the TNNP condition, and give an example with $M=4$ showing that necessity fails for the BKP equation when only $t_1,t_3,t_5$ vary.
In Section~\ref{sec:4}, we start from Hirota-type solutions and recover general BKP soliton $\tau$-functions by further degenerating the Prym $M$-theta function. We then present a vertex operator representation of these $\tau$-functions and establish the non-crossing criterion for products of such operators to preserve the TNNP property.
Finally, in Section~\ref{sec:5}, we use the Wick relations to construct weighted layered polygons for TNNP matrices and discuss the realizability of Pfaffian supports.

\medskip

\section{Riemann theta functions on singular curves and Prym varieties }\label{sec:2}
In this section, we briefly review the construction of the $M$-theta function as a singular limit of the Riemann theta function and describe its Prym analogue for a double covering of curves. We also give the cross-ratio formulas for the limiting off-diagonal periods.

\subsection{The Riemann theta function on a singular curve}\label{subsec:2.1}

We briefly review the construction of the Riemann theta function on a singular curve via a singular limit following Mumford~\cite{Mu:84}.

Let $\mathcal{C}$ be a compact Riemann surface of genus $g$. Choose a canonical homology basis
\[
\{a_1,\ldots,a_g,b_1,\ldots,b_g\},
\]
and let $\{\omega_1,\ldots,\omega_g\}$ be a basis of normalized holomorphic differentials on $\mathcal{C}$. The $g\times g$ period matrix
$\Omega=(\Omega_{i,j})_{1\leq i,j\leq g}$ is determined by
\begin{equation}\label{eq:period-matrix}
\oint_{a_i}\omega_j=\delta_{ij},\qquad\oint_{b_i}\omega_j=\Omega_{i,j},\qquad\text{for}\qquad
1\leq i,j\leq g.
\end{equation}
Note that the matrix $\Omega$ is symmetric and its imaginary part is positive definite. For $\mathbf{z}=(z_1,\ldots,z_g)^T\in\mathbb{C}^{g}$,
the Riemann theta function associated with $\mathcal{C}$ (see, e.g.,~\cite{Mu:83}) is defined by
\begin{equation}\label{eq:Riemann}
\vartheta_g(\mathbf{z};\Omega)=\sum_{\mathbf{m}\in\mathbb{Z}^g}\exp\left\{2\pi i\left(\frac{1}{2}\mathbf{m}^T\Omega\mathbf{m}+\mathbf{m}^T\mathbf{z}\right)\right\}.
\end{equation}

We next consider the singular curve obtained in the degeneration. Let $\mathcal{C}_0$ be a rational singular curve of arithmetic genus $g$ whose singularities are ordinary double points $\operatorname{Sing}(\mathcal{C}_0)=\{p_1,\ldots,p_g\}$. Let
\[
\pi:\mathbb{P}^1\longrightarrow\mathcal{C}_0
\]
be its normalization. For each singular point $p_k$, we write
\begin{equation}\label{eq:node}
\pi^{-1}(p_k)=\{\alpha_k,\beta_k\}\qquad\text{with}\qquad k=1,\ldots,g.
\end{equation}
Thus, $\mathcal{C}_0$ is obtained from $\mathbb{P}^1$ by identifying $\alpha_k$ with $\beta_k$ for each $k=1,\ldots,g$.

The theta function on $\mathcal{C}_0$ arises as a singular limit of the Riemann theta function on the smooth curve $\mathcal{C}$. We choose the homology basis so that each cycle $a_k$ shrinks to the singular point $p_k$ in this limit. The diagonal entries of the period matrix then satisfy
\begin{equation}\label{eq:limits}
\operatorname{Im}\Omega_{k,k}\longrightarrow+\infty\qquad\text{for}\qquad
1\leq k\leq g.
\end{equation}
On the normalization $\mathbb{P}^1$, the rescaled differentials $2\pi i\,\omega_k$ converge to the differentials of the third kind~\cite{I:22,Ka:11},
\begin{equation}\label{eq:third-kind}
\widetilde{\omega}_k(z)=\left(\frac{1}{z-\alpha_k}-\frac{1}{z-\beta_k}\right)dz\qquad\text{for}\qquad k=1,\ldots,g.
\end{equation}
For $j\neq k$, the off-diagonal period has the finite limit (see, e.g.,~\cite{F:73}):
\begin{equation}\label{eq:degenerate-period}
\Omega_{j,k}\longrightarrow\widetilde{\Omega}_{j,k}=\frac{1}{2\pi i}\int_{\beta_j}^{\alpha_j}\widetilde{\omega}_k(z).
\end{equation}
Evaluating the integral gives
\begin{equation}\label{eq:Omega}
\widetilde{\Omega}_{j,k}=\frac{1}{2\pi i}\ln\frac{(\alpha_j-\alpha_k)(\beta_j-\beta_k)}{(\alpha_j-\beta_k)(\beta_j-\alpha_k)}.
\end{equation}
In particular, the off-diagonal periods in the singular limit are determined by the cross-ratios associated with the pairs
$\{\alpha_j,\beta_j\}$ and $\{\alpha_k,\beta_k\}$ on the normalization.

Taking the limit~\eqref{eq:limits} directly in \eqref{eq:Riemann} leaves only the constant term. A nontrivial limit is obtained
by evaluating the theta function at the shifted argument $\widetilde{\mathbf{z}}=(\widetilde{z}_1,\ldots,\widetilde{z}_g)^T$, where
\begin{equation}\label{eq:theta-shift}
\widetilde{z}_k=z_k-\frac{1}{2}\Omega_{k,k}
\qquad\text{for}\qquad k=1,\ldots,g.
\end{equation}
Substituting this shift into~\eqref{eq:Riemann} gives
\begin{equation}\label{eq:RiemannS}
\vartheta_g(\widetilde{\mathbf{z}};\Omega)
=\sum_{\mathbf{m}\in\mathbb{Z}^g}\exp\left\{2\pi i\left(\frac{1}{2}\sum_{k=1}^g m_k(m_k-1)\Omega_{k,k}+\sum_{k<l}m_km_l\Omega_{k,l}+\sum_{k=1}^g m_kz_k
\right)\right\}.
\end{equation}
Since $\operatorname{Im}\Omega_{k,k}\to+\infty$ for every $k$, only the terms with $\mathbf{m}\in\{0,1\}^g$ contribute in the limit, which gives
\begin{align*}
\vartheta_g(\widetilde{\mathbf{z}};\Omega)\longrightarrow\widetilde{\vartheta}_g(\mathbf{z};\widetilde{\Omega})
&:=\sum_{\mathbf{m}\in\{0,1\}^g}\exp\left\{2\pi i\left(\sum_{k<l}m_km_l\widetilde{\Omega}_{k,l}+\sum_{k=1}^g m_kz_k\right)\right\}.
\end{align*}
The finite theta function $\widetilde{\vartheta}_g$ is referred to as the $M$-theta function after Mumford~\cite{K:24,Mu:84}.

\subsection{The Prym theta function on a singular curve}\label{subsec:2.2}
We now extend the singular curve construction of the previous subsection to the Prym setting. For the construction of quasi-periodic BKP solutions from Prym
theta functions, see~\cite{DJKM:1982V}. Let
\[
\mu:\widetilde{\mathcal{C}}_0\longrightarrow\mathcal{C}_0
\]
be a double covering endowed with an involution
\[
\iota:\widetilde{\mathcal{C}}_0\longrightarrow\widetilde{\mathcal{C}}_0,\qquad\mu\circ\iota=\mu,
\]
which interchanges the two sheets of the covering. The differentials associated with the Prym variety are characterized by their anti-invariance under pullback
by $\iota$ (see, e.g., \cite{K:24,Mu:74}).

Let $\widetilde{\pi}:\mathbb{P}^1\longrightarrow\widetilde{\mathcal{C}}_0$ denote the normalization. Choosing a coordinate $z$ on $\mathbb{P}^1$ in which
the induced involution, again denoted by $\iota$, takes the form $\iota(z)=-z$, we write the anti-invariance condition for the Prym differentials
$\widetilde{\omega}^{B}_k$ as
\begin{equation}\label{eq:B-involution}
\iota^*\widetilde{\omega}^{B}_k=-\widetilde{\omega}^{B}_k.
\end{equation}
We assume that $\mu^{-1}(p_k)$ consists of two ordinary double points $p_k^\pm$ interchanged by $\iota$ for each $k=1,\ldots,g$, and that these $2g$ points are all the singular points of $\widetilde{\mathcal{C}}_0$. Reusing the notation $\alpha_k,\beta_k$ for the preimages of $p_k^+$ under $\widetilde{\pi}$, we have
\[
\mu(p_k^\pm)=p_k,\qquad\widetilde{\pi}^{-1}(p_k^+)=\{\alpha_k,\beta_k\},\qquad\widetilde{\pi}^{-1}(p_k^-)=\{-\beta_k,-\alpha_k\}.
\]
These preimages are chosen to lie away from the fixed points $0$ and $\infty$ of the induced involution, so that $\alpha_k\beta_k\neq0$.

We introduce the differentials associated with these two pairs by
\begin{align}
\widetilde{\omega}^{+}_k(z)
&=\left(\frac{1}{z-\alpha_k}-\frac{1}{z-\beta_k}\right)dz,\qquad\widetilde{\omega}^{-}_k(z)=\left(\frac{1}{z+\beta_k}-\frac{1}{z+\alpha_k}\right)dz.
\end{align}
The $B$-type differential is then defined by
\begin{equation}\label{eq:B-differential}
\widetilde{\omega}^{B}_k(z)=\widetilde{\omega}^{+}_k(z)+\widetilde{\omega}^{-}_k(z)=\left(\frac{1}{z-\alpha_k}-\frac{1}{z-\beta_k}+\frac{1}{z+\beta_k}-\frac{1}{z+\alpha_k}\right)dz.
\end{equation}
Since $\iota^*\widetilde{\omega}^{+}_k=-\widetilde{\omega}^{-}_k$ and $\iota^*\widetilde{\omega}^{-}_k=-\widetilde{\omega}^{+}_k$, the differential $\widetilde{\omega}^{B}_k$ satisfies \eqref{eq:B-involution}.

Following the Prym period normalization of~\cite[Section~2]{DJKM:1982V}, we choose an adapted canonical homology basis $\{a_j^\pm,b_j^\pm\}_{j=1}^g$ on an $\iota$-equivariant smoothing of the paired nodes, with $\iota_*a_j^+=-a_j^-$ and $\iota_*b_j^+=-b_j^-$. The cycle $a_j^+$ is oriented positively around the branch at $\alpha_j$.
The corresponding $a$-normalized differentials satisfy
$\iota^*\omega_k^\pm=-\omega_k^\mp$. Thus $\tfrac12(\omega_k^++\omega_k^-)$ has period $\delta_{jk}$ on $a_j^++a_j^-$ and equal periods on $b_j^+$ and $b_j^-$. The Prym period matrix has entries
\[
\Omega^B_{j,k}
=\int_{b_j^++b_j^-}\tfrac12(\omega_k^++\omega_k^-)
=\int_{b_j^+}(\omega_k^++\omega_k^-).
\]
As the $a$-cycles shrink, $2\pi i(\omega_k^++\omega_k^-)$ converges to the differential $\widetilde{\omega}_k^B$ in~\eqref{eq:B-differential}. For $j\ne k$, the limiting path of $b_j^+$ runs from $\beta_j$ to $\alpha_j$, so the limiting off-diagonal Prym period is
\begin{equation}\label{eq:B-period}
\begin{aligned}
\widetilde{\Omega}^{B}_{j,k}
&=\frac{1}{2\pi i}\int_{\beta_j}^{\alpha_j}
  \widetilde{\omega}^{B}_k(z)
 =\widetilde{\Omega}^{+}_{j,k}
  +\widetilde{\Omega}^{-}_{j,k}\\
&=\frac{1}{2\pi i}\ln\left[
\frac{(\alpha_j-\alpha_k)(\beta_j-\beta_k)}
     {(\alpha_j-\beta_k)(\beta_j-\alpha_k)}
\frac{(\alpha_j+\beta_k)(\beta_j+\alpha_k)}
     {(\alpha_j+\alpha_k)(\beta_j+\beta_k)}
\right],
\end{aligned}
\end{equation}
where $\widetilde{\Omega}^{+}_{j,k}$ is given by the cross-ratio expression in~\eqref{eq:Omega}, while $\widetilde{\Omega}^{-}_{j,k}$ is obtained from the same
expression by replacing the ordered pair $(\alpha_k,\beta_k)$ with $(-\beta_k,-\alpha_k)$.

Each $\Omega^B_{k,k}$ is the sum of a diagonal and an off-diagonal period of the covering curve, so $\operatorname{Im}\Omega^B_{k,k}\to+\infty$ by the period limits in the preceding subsection. Evaluating the Prym theta function at $\widetilde{z}_k=z_k-\tfrac12\Omega^B_{k,k}$ with $z_k$ fixed leaves only the terms with $\mathbf{m}\in\{0,1\}^g$ in the limit, giving the Prym $M$-theta function
\begin{align}
\widetilde{\vartheta}^{B}_g
(\mathbf{z};\widetilde{\Omega}^{B})
&=\sum_{\mathbf{m}\in\{0,1\}^g}\exp\left\{2\pi i\left(\sum_{j<k}m_jm_k\widetilde{\Omega}^{B}_{j,k}+\sum_{k=1}^g m_kz_k\right)\right\}\nonumber\\
&=1+\sum_{k=1}^g\exp\left\{2\pi i z_k\right\}+\sum_{1\leq j<k\leq g}\exp\left\{2\pi i\left(\widetilde{\Omega}^{B}_{j,k}+z_j+z_k\right)\right\}+\cdots\nonumber\\
&\quad+\exp\left\{2\pi i\left(\sum_{j<k}\widetilde{\Omega}^{B}_{j,k}+\sum_{k=1}^g z_k\right)\right\}.\label{eq:Prym-Mtheta}
\end{align}
For a suitable parametrization of $\mathbf{z}$ and $\widetilde{\Omega}^{B}$, this function is given by a Pfaffian formula, as noted in~\cite[Remark~2.3]{K:24}. We will show below that the BKP soliton $\tau$-functions arise from a further degeneration of this Prym $M$-theta function.

\section{The BKP equation and Pfaffian soliton solutions}\label{sec:3}

In this section, we briefly review the Hirota bilinear form of the BKP equation and the Pfaffian construction of soliton solutions.
We derive the exponential expansion of the $\tau$-function in terms of the principal Pfaffians of the coefficient matrix and ask whether positivity of $\tau$ forces these Pfaffians to be nonnegative. For the BKP equation, we give an example with four positive spectral parameters in which one principal Pfaffian is negative, yet $\tau$
is strictly positive for all $(t_1,t_3,t_5)\in\mathbb{R}^3$.

\subsection{The BKP equation and bilinear form}\label{subsec:3.1}

It is known that the BKP equation can be written in the Hirota bilinear form~\cite{H:04}:
\begin{equation}\label{eq:BKP-bilinear}
\left(D_1^6-5D_1^3D_3-5D_3^2+9D_1D_5\right)\tau\cdot\tau=0,
\end{equation}
where $D_n$ denotes the Hirota bilinear operator with respect to $t_n$. For functions $f$ and $g$, the Hirota bilinear operator is defined by
\begin{equation}\label{eq:Hirota-D}
D_i^mD_j^n g\cdot f:=
\sum_{\mu=0}^m\sum_{\nu=0}^n(-1)^{\mu+\nu}\binom{m}{\mu}\binom{n}{\nu}\frac{\partial^{m-\mu+n-\nu}g}{\partial t_i^{m-\mu}\partial t_j^{n-\nu}}\frac{\partial^{\mu+\nu}f}{\partial t_i^\mu\partial t_j^\nu}.
\end{equation}

The bilinear equation~\eqref{eq:BKP-bilinear} admits Pfaffian solutions of the form~\cite{H:04,Hi:89a}
\begin{equation}\label{eq:BKP-Pfaffian}
\tau(t_1,t_3,t_5)=\operatorname{Pf}(1,2,\ldots,2N),
\end{equation}
where the Pfaffian entries are given by
\begin{equation}\label{eq:BKP-Pfaffian-entry}
\operatorname{Pf}(i,j)=c_{i,j}+\int^{t_1}D_1f_i\cdot f_j\,dt_1.
\end{equation}
Here $c_{i,j}=-c_{j,i}$ are constants, and the functions
$f_i$ are chosen to satisfy the dispersion relations
\begin{equation}\label{eq:BKP-dispersion}
\frac{\partial f_i}{\partial t_3}=\frac{\partial^3f_i}{\partial t_1^3},\qquad \frac{\partial f_i}{\partial t_5}=\frac{\partial^5f_i}{\partial t_1^5}.
\end{equation}

\subsection{BKP solitons}\label{subsec:3.2}

To obtain soliton solutions, we take the functions $f_i$ in~\eqref{eq:BKP-Pfaffian-entry} to be finite sums of exponential solutions of~\eqref{eq:BKP-dispersion},
\begin{equation}\label{eq:BKP-f}
f_i(t_1,t_3,t_5)=\sum_{j=1}^M b_{i,j}e^{\xi_j(t_1,t_3,t_5)}\qquad\text{with}\qquad \xi_j(t_1,t_3,t_5)=q_jt_1+q_j^3t_3+q_j^5t_5,
\end{equation}
where $M\geq2N$, the coefficients $b_{i,j}$ are constants, and the spectral parameters $q_1,\ldots,q_M$ are chosen
so that $q_\mu+q_\nu\neq0$ for $1\leq\mu,\nu\leq M$. We integrate each exponential term with respect to $t_1$, setting its constant of integration to zero. The Pfaffian entries are then
\begin{align}
\operatorname{Pf}(i,j)&=c_{i,j}+\sum_{\mu,\nu=1}^Mb_{i,\mu}b_{j,\nu}\frac{q_\mu-q_\nu}{q_\mu+q_\nu}e^{\xi_\mu+\xi_\nu}.\label{eq:BKP-Pfaffian-exp}
\end{align}

We set $C=(c_{i,j})_{1\leq i,j\leq2N}$ and introduce the coefficient matrix $B$ and the skew-symmetric matrix $E$ as follows:
\[
B=(b_{i,j})_{\substack{1\leq i\leq 2N\\1\leq j\leq M}},
\qquad
E=(E_{i,j})_{1\leq i,j\leq M},
\qquad
E_{i,j}=\frac{q_i-q_j}{q_i+q_j}e^{\xi_i+\xi_j}.
\]
The $\tau$-function then has the matrix form
\[
\tau(t_1,t_3,t_5)=\operatorname{Pf}(C+BEB^T).
\]
In what follows, we assume that $C$ is nonsingular. There is a nonsingular constant matrix $R$ such that $RCR^T=J$, where
\begin{equation}\label{eq:Jmatrix}
J=\operatorname{diag}\left(\underbrace{
\begin{pmatrix}0&1\\-1&0\end{pmatrix},\ldots,\begin{pmatrix}0&1\\-1&0\end{pmatrix}}_{N}\right).
\end{equation}
The congruence transformation sends $C+BEB^T$ to $J+(RB)E(RB)^T$, and the Pfaffian identity gives
\[
\operatorname{Pf}\left(J+(RB)E(RB)^T\right)
=\det(R)\,\tau(t_1,t_3,t_5).
\]
We rescale $\tau$ by the nonzero constant $\det(R)$, relabel $RB$ as $B$, and write the normalized $\tau$-function as
\begin{equation}\label{eq:BKP-JBE}
\tau(t_1,t_3,t_5)=\operatorname{Pf}\left(J+BEB^T\right).
\end{equation}

\begin{remark}\label{rem:J-normalization}
The congruence normalization above does not determine a unique pairing of the basis vectors. Let $R_0$ satisfy $R_0CR_0^T=J$, and let $P$ be a signed permutation matrix,
that is, a matrix with exactly one nonzero entry $\pm1$ in each row and column. We set
\[
R_\pi=PR_0,\qquad J_\pi=PJP^T,
\]
so that $R_\pi C R_\pi^T=J_\pi$. The nonzero entries of $J_\pi$ determine a decomposition of $\{1,\ldots,2N\}$ into $N$ disjoint pairs. For $2N=4$, the three possible pairings are
\[
\{1,2\}\sqcup\{3,4\},\qquad\{1,3\}\sqcup\{2,4\},\qquad\{1,4\}\sqcup\{2,3\}.
\]
The same pairings occur in the matrices $J_0,J_1,J_2$ of~\cite[Example~2.2]{KM:06}. The identity
\[
\operatorname{Pf}\left(J_\pi+BEB^T\right)
=\det(P)\operatorname{Pf}\left(J+(P^TB)E(P^TB)^T\right)
\]
shows that the choice of $J_\pi$ can be absorbed into the coefficient matrix by replacing $B$ with $P^TB$,
up to a nonzero constant factor. We therefore use the standard form $J$ in~\eqref{eq:Jmatrix} throughout the rest of the paper.
\end{remark}

As shown in \cite{YKY:20}, the $\tau$-function \eqref{eq:BKP-JBE} of the BKP equation can be rewritten as
\begin{equation}\label{eq:BKP-block}
\tau(t_1,t_3,t_5)=\operatorname{Pf}\left[\begin{pmatrix}I_{2N} & I_{2N}\end{pmatrix}
\begin{pmatrix}
J & O_{2N}\\
O_{2N} & BEB^T
\end{pmatrix}
\begin{pmatrix}
I_{2N}\\I_{2N}
\end{pmatrix}\right],
\end{equation}
where $I_{2N}$ is the identity matrix of order $2N$, and $O_{2N}$ is the zero matrix of order $2N$. We then derive an explicit expansion of~\eqref{eq:BKP-block} by using the following Pfaffian minor-summation formula.
\begin{lemma}{\cite{IW:95}}\label{lem:Pf-sum}
Let $A$ be a $2n\times m$ matrix with $m\geq 2n$, and let $S$ be an $m\times m$ skew-symmetric matrix. Then
\begin{equation}\label{eq:Pf-sum}
\operatorname{Pf}(ASA^T)=\sum_{\substack{I\subseteq[m]\\ |I|=2n}}\det\left(A_{\{I\}}\right)\operatorname{Pf}\left(S_{\{I\}}^{\{I\}}\right),
\end{equation}
where $I=\{i_1<\cdots<i_{2n}\}\subseteq[m]:=\{1,\ldots,m\}$, and in the submatrix notation, the superscript specifies the set of rows and the subscript specifies the set of columns used to form the corresponding submatrix.
\end{lemma}

We define
\[
\mathcal{B}:=B^TJB,\qquad K_{i,j}:=\frac{q_i-q_j}{q_i+q_j},
\]
where $\mathcal{B}$ is an $M\times M$ skew-symmetric matrix. Applying Lemma~\ref{lem:Pf-sum} successively to~\eqref{eq:BKP-block}, as in~\cite{YKY:20},
and using Schur's Pfaffian identity for the principal submatrices of $E$, we express the $\tau$-function as
\begin{equation}\label{eq:BKP-tau-expansion}
\tau(t_1,t_3,t_5)
=\sum_{r=0}^{N}
 \sum_{\substack{I\subseteq[M]\\ |I|=2r}}
 \operatorname{Pf}\left(\mathcal{B}_{\{I\}}^{\{I\}}\right)
 \left(\prod_{\substack{i<j\\ i,j\in I}}K_{i,j}\right)
 e^{\sum_{i\in I}\xi_i}.
\end{equation}
Here $\operatorname{Pf}\left(\mathcal{B}_{\{\varnothing\}}^{\{\varnothing\}}\right)=1$. Note that this expansion can also be obtained from the neutral-fermion construction (see \cite{NO:05} for details).

\begin{remark}\label{rem:B-factorization}
For fixed $N$, a real skew-symmetric matrix $\mathcal{B}\in\mathbb{R}^{M\times M}$ admits a factorization
\[
\mathcal{B}=B^T J B,\qquad B\in\mathbb{R}^{2N\times M}
\]
if and only if $\operatorname{rank}\mathcal{B}\leq 2N$. This follows from the canonical form of real skew-symmetric matrices.
\end{remark}

\begin{remark}
On the slice $t_3=t_5=0$, a normalized boundary limit of~\eqref{eq:BKP-tau-expansion} agrees with a particular type~$B_2$ full Kostant--Toda $\tau$-function of Xie~\cite[p.~135]{Xie:21}. Take $N=1$, $M=3$, and $q_1>q_2>q_3>0$, and let $\mathcal{B}$ be the $3\times 3$ skew-symmetric matrix whose entries above the diagonal are
\[
\mathcal{B}_{1,2}=K_{1,2}^{-1},\qquad\mathcal{B}_{1,3}=\mathcal{B}_{2,3}=1.
\]
As $q_3\to 0^+$ with $q_1$ and $q_2$ fixed, we have $\xi_3\to 0$ and $K_{1,3},K_{2,3}\to 1$. Hence
\[
\tau\longrightarrow
1+e^{\xi_1}+e^{\xi_2}+e^{\xi_1+\xi_2}=(1+e^{\xi_1})(1+e^{\xi_2}).
\]
At $t_3=t_5=0$, dividing this limit by $4e^{(q_1+q_2)t_1/2}$ gives $\cosh(q_1t_1/2)\cosh(q_2t_1/2)$, which is Xie's $\tau_1(t)$ with $(\lambda_1,\lambda_2,t)=(q_1,q_2,t_1)$.
\end{remark}

\subsection{Regularity and totally nonnegative Pfaffians}\label{subsec:3.3}

The expansion~\eqref{eq:BKP-tau-expansion} gives the following \emph{sufficient condition} for regularity.
\begin{corollary}\label{cor:BKP-regularity}
Suppose that the real spectral parameters are ordered as
\[
q_1^2>q_2^2>\cdots>q_M^2>0.
\]
This ordering gives $K_{i,j}>0$ for $i<j$. Assume further that the real skew-symmetric coefficient matrix $\mathcal{B}$ is totally nonnegative in the Pfaffian sense \textup{(}TNNP\textup{)}, that is,
\begin{equation*}
\operatorname{Pf}\left(\mathcal{B}_{\{I\}}^{\{I\}}\right)\geq 0\qquad\text{for all}\qquad |I|=2r,\qquad r=0,\ldots,N.
\end{equation*}
Then the expansion~\eqref{eq:BKP-tau-expansion} has nonnegative terms and a constant term equal to $1$, so the $\tau$-function is strictly positive for all $(t_1,t_3,t_5)\in\mathbb{R}^3$ and gives a regular BKP soliton solution.
\end{corollary}

See also Chang~\cite{Chang:25} for the use of totally nonnegative Pfaffians in the study of regular BKP line solitons.
\begin{example}\label{ex:BKP-one-soliton}
For $N=1$ and $M=2$, the matrix $\mathcal{B}$ takes the form
\[
\mathcal{B}=B^TJB=\begin{pmatrix}0&\mathcal{B}_{1,2}\\-\mathcal{B}_{1,2}&0\end{pmatrix}.
\]
The $\tau$-function is then given by
\[
\tau(t_1,t_3,t_5)=1+\mathcal{B}_{1,2}K_{1,2}e^{\xi_1+\xi_2}.
\]
For $q_1^2>q_2^2>0$ and $\mathcal{B}_{1,2}>0$, this $\tau$-function gives a regular one-soliton solution of the BKP equation by Corollary~\ref{cor:BKP-regularity}.
\end{example}

A natural question is whether the TNNP condition is also necessary for regularity, or more directly for the positivity of the $\tau$-function. For KP solitons arising from the real Grassmannian with generic real spectral parameters ordered as $\kappa_1<\cdots<\kappa_M$, regularity for all $(t_1,t_2,t_3)\in\mathbb{R}^3$ forces all nonzero Pl\"ucker coordinates to have the same sign~\cite[Theorem~12.1]{KW:13}. For the BKP hierarchy, we show that the TNNP condition is necessary for positivity when the first $M$ odd time variables $t_1,t_3,\ldots,t_{2M-1}$ are allowed to vary. We take the functions $f_i$ to satisfy the dispersion relations
\[
\partial_{t_{2k-1}}f_i=\partial_{t_1}^{2k-1}f_i, \qquad k=2,\ldots,M,
\]
so that the expansion~\eqref{eq:BKP-tau-expansion} retains its form. Under the spectral ordering of Corollary~\ref{cor:BKP-regularity}, the phases $\xi_1,\ldots,\xi_M$ can be prescribed independently by varying these times. This gives the following equivalence.

\begin{proposition}\label{prop:BKP-odd-time-positivity}
Assume the spectral ordering of Corollary~\ref{cor:BKP-regularity}, and let $\mathcal{B}=B^TJB$ be a real skew-symmetric $M\times M$ coefficient matrix. Consider the BKP $\tau$-function~\eqref{eq:BKP-tau-expansion} with phases
\[
\xi_i=\sum_{k=1}^{M}q_i^{2k-1}t_{2k-1},
\qquad i=1,\ldots,M.
\]
Then $\tau>0$ for all $(t_1,t_3,\ldots,t_{2M-1})\in\mathbb{R}^M$
\emph{if and only if} $\mathcal{B}$ is TNNP.
\end{proposition}

\begin{proof}
Sufficiency follows by the same argument as in Corollary~\ref{cor:BKP-regularity}. Conversely, suppose that $\mathcal{B}$ is not TNNP, so that $\operatorname{Pf}(\mathcal{B}_{\{I\}}^{\{I\}})<0$ for some even index set $I\subseteq [M]$. Since $\operatorname{Pf}(\mathcal{B}_{\{\varnothing\}}^{\{\varnothing\}})=1$ and $\operatorname{rank}\mathcal{B}\leq 2N$, we have $2\leq |I|\leq 2N$, and the term indexed by $I$ appears in~\eqref{eq:BKP-tau-expansion}.

Because $q_1,\ldots,q_M$ are real and nonzero with pairwise distinct squares, Lagrange interpolation at the nodes $q_i^2$ gives a real polynomial $h$ of degree at most $M-1$ such that
\[
h(q_i^2)=
\begin{cases}
1/q_i, & i\in I,\\
-1/q_i, & i\notin I.
\end{cases}
\]
Write $q\,h(q^2)=\sum_{k=1}^{M}a_k q^{2k-1}$ with $a_k\in\mathbb{R}$, and set $t_{2k-1}=s\,a_k$ for $s>0$. Then $\xi_i=s\,q_i h(q_i^2)$ equals $s$ for $i\in I$ and $-s$ for $i\notin I$. For any even subset $J\subseteq [M]$, the exponent of the term indexed by $J$ is
\[
\sum_{j\in J}\xi_j = s\bigl(|I\cap J|-|J\setminus I|\bigr) = s\bigl(|I|-|I\setminus J|-|J\setminus I|\bigr).
\]
This exponent equals $s|I|$ for $J=I$, while for every $J\neq I$ we have $|I\setminus J|+|J\setminus I|\geq 1$ and hence the exponent is at most $s(|I|-1)$. As $s\to+\infty$, factoring out $e^{s|I|}$ gives
\[
\tau = e^{s|I|}\!\left(\operatorname{Pf}\bigl(\mathcal{B}_{\{I\}}^{\{I\}}\bigr)\prod_{\substack{i<j\\ i,j\in I}} K_{i,j} + O(e^{-s})\right).
\]
Since $K_{i,j}>0$ for $i<j$ under the spectral ordering, the leading coefficient is negative, so $\tau<0$ for sufficiently large $s$.
\end{proof}

Under the spectral ordering $q_1^2>\cdots>q_M^2>0$, the three times $t_1,t_3,t_5$ suffice to prescribe all $M$ phases independently when $M\leq 3$. In this case, Corollary~\ref{cor:BKP-regularity} and Proposition~\ref{prop:BKP-odd-time-positivity} imply that $\tau(t_1,t_3,t_5)>0$ on $\mathbb{R}^3$ if and only if $\mathcal{B}$
is TNNP. This equivalence can already fail for $M=4$. In the following example, a fixed matrix with a negative principal Pfaffian gives $\tau>0$ on $\mathbb{R}^3$ for an open set of positive spectral parameters.

\begin{example}\label{ex:non-TNNP-regular}
Take $N=2$, $M=4$, and $(q_1,q_2,q_3,q_4)=(4,3,2,1)$, so that $q_1^2>q_2^2>q_3^2>q_4^2>0$ with $K_{1,2}=1/7$, $K_{2,3}=1/5$, $K_{3,4}=1/3$, and $K_{2,4}=1/2$. For $\lambda>0$, let $\mathcal{B}$ be the real skew-symmetric $4\times 4$ matrix whose only nonzero strictly upper triangular entries are
\[
\mathcal{B}_{1,2}=7,\qquad \mathcal{B}_{2,3}=5,\qquad
\mathcal{B}_{3,4}=3,\qquad \mathcal{B}_{2,4}=-2\lambda.
\]
By Remark~\ref{rem:B-factorization}, $\mathcal{B}$ admits a factorization $\mathcal{B}=B^T J B$ with $B\in\mathbb{R}^{4\times 4}$. Since $\operatorname{Pf}(\mathcal{B})=21$ and $\prod_{1\leq i<j\leq 4}K_{i,j}=1/1050$, the expansion~\eqref{eq:BKP-tau-expansion} gives
\[
\tau(t_1,t_3,t_5)
=1+e^{\xi_1+\xi_2}+e^{\xi_2+\xi_3}+e^{\xi_3+\xi_4}-\lambda e^{\xi_2+\xi_4}+\frac{1}{50}e^{\xi_1+\xi_2+\xi_3+\xi_4}.
\]

For these spectral parameters, the phases $\xi_i=q_i t_1+q_i^3 t_3+q_i^5 t_5$ satisfy
\[
\xi_2+\xi_4=\frac{1}{7}\cdot 0+\frac{2}{35}(\xi_1+\xi_2)+\frac{3}{5}(\xi_2+\xi_3)+\frac{1}{5}(\xi_3+\xi_4)
\]
on $\mathbb{R}^3$. For positive coefficients $c_1,\dots,c_4$ and positive weights $w_1,\dots,w_4$ summing to $1$, the weighted arithmetic--geometric mean inequality gives
\[
\sum_{k=1}^4 c_k e^{\phi_k}=\sum_{k=1}^4 w_k\Bigl(\frac{c_k}{w_k}e^{\phi_k}\Bigr)\geq\Biggl(\prod_{k=1}^4\Bigl(\frac{c_k}{w_k}\Bigr)^{w_k}\Biggr)e^{\sum_{k=1}^4 w_k\phi_k}.
\]
Taking $c_1=\cdots=c_4=1$ with the four weights above yields
\[
1+e^{\xi_1+\xi_2}+e^{\xi_2+\xi_3}+e^{\xi_3+\xi_4}\geq \lambda_0 e^{\xi_2+\xi_4},
\]
where $\lambda_0=7^{1/7}(35/2)^{2/35}(5/3)^{3/5}5^{1/5}\approx 2.915$. Since the last term in the expansion is strictly positive, $\tau>0$ on $\mathbb{R}^3$ for $0<\lambda\leq\lambda_0$, even though $\operatorname{Pf}(\mathcal{B}_{\{2,4\}}^{\{2,4\}})=\mathcal{B}_{2,4}=-2\lambda<0$. In particular, for $1<\lambda\leq\lambda_0$, the negative term at the origin is larger in absolute value than every positive term. If $t_7$ is also allowed to vary, the four phases can be prescribed independently; taking
$(\xi_1,\xi_2,\xi_3,\xi_4)=(-s,s,-s,s)$ gives $\tau=\frac{201}{50}-\lambda e^{2s}<0$ for $s>\frac{1}{2}\log\bigl(\frac{201}{50\lambda}\bigr)$, in agreement
with Proposition~\ref{prop:BKP-odd-time-positivity}.

There is an open neighborhood of $(4,3,2,1)$ in which the three-time $\tau$-function remains strictly positive on $\mathbb{R}^3$ for all $0<\lambda\leq 2$. To see this, write
$v_I=\sum_{i\in I}(q_i,q_i^3,q_i^5)$, so that $\sum_{i\in I}\xi_i=v_I\cdot(t_1,t_3,t_5)$. At $(4,3,2,1)$, the vectors $v_{12},v_{23},v_{34}$ are linearly independent, and the
four weights above are the barycentric coordinates of $v_{24}$ in the tetrahedron with vertices $0,v_{12},v_{23},v_{34}$. Near $(4,3,2,1)$, these coordinates $w_1,\dots,w_4$ remain positive and vary continuously, as do the coefficients $c_1=1$, $c_2=7K_{1,2}$, $c_3=5K_{2,3}$, and $c_4=3K_{3,4}$ of the first four terms. The spectral ordering is also preserved nearby, so $K_{i,j}>0$ for $i<j$ and the last term of $\tau$ remains positive. For $\lambda=2$, positivity of $\tau$ on $\mathbb{R}^3$ then follows from
$\prod_{k=1}^4(c_k/w_k)^{w_k}>4K_{2,4}$. Both sides depend continuously on the spectral parameters, and at $(4,3,2,1)$ this inequality reduces to $\lambda_0>2$. It therefore persists in an open neighborhood of $(4,3,2,1)$, and since decreasing $\lambda$ only increases $\tau$, the same neighborhood works for all $0<\lambda\leq 2$.
\end{example}

The convex combination of phases in Example~\ref{ex:non-TNNP-regular} also shows that knowing which terms attain the maximum at each point of $\mathbb{R}^3$ does not determine which principal Pfaffians are nonzero, even for TNNP matrices. Fix $(q_1,q_2,q_3,q_4)=(4,3,2,1)$ and replace $\mathcal{B}_{2,4}=-2\lambda$ by $\mathcal{B}_{2,4}=2\lambda$
with $0<\lambda<1$. The resulting matrix is TNNP, and its full Pfaffian remains $21$. Since $0<\lambda<1$, the same convex combination leads to
\[
\lambda e^{\xi_2+\xi_4}
<\max\bigl\{1,\,e^{\xi_1+\xi_2},\,e^{\xi_2+\xi_3},
                 \,e^{\xi_3+\xi_4}\bigr\}
\]
on $\mathbb{R}^3$. Thus setting $\mathcal{B}_{2,4}=0$ removes the $\{2,4\}$-term from the expansion while preserving, at every point of $\mathbb{R}^3$, the set of terms attaining the maximum.

\begin{remark}\label{rem:KP-contrast}
For a KP soliton associated with $\text{Gr}(2,4)$, every nonzero term can be made uniquely dominant in absolute value. Indeed, the terms have the form $c_{ij}e^{\theta_i+\theta_j}$, where $\theta_i=\kappa_i t_1+\kappa_i^2t_2+\kappa_i^3t_3$ and the four spectral parameters are real and distinct~\cite{K:24,KW:13}. Fix a pair $\{i,j\}$ with $c_{ij}\neq 0$. By interpolation, there is a polynomial $P$ of degree at most three taking the value $1$ at $\kappa_i,\kappa_j$ and $0$ at the other two spectral parameters. Choose the times so that
\[
\theta_\ell=s\bigl(P(\kappa_\ell)-P(0)\bigr).
\]
Since every pair phase has the same shift $-2sP(0)$, the phase $\theta_i+\theta_j$ exceeds every other pair phase by at least $s$ for $s>0$. Thus the $\{i,j\}$-term dominates for all sufficiently large $s$. In particular, coefficients of opposite signs force the KP $\tau$-function to take both signs.

The BKP expansion in Example~\ref{ex:non-TNNP-regular} contains terms involving zero, two, or four of the odd-time phases $\xi_i$, so a common shift of the $\xi_i$ changes the relative magnitudes of the terms. 
\end{remark}

\section{Degenerate Prym $M$-theta functions and BKP solitons} \label{sec:4}
In this section, we first express the Hirota-type $N$-soliton $\tau$-function as a Prym $M$-theta function associated with disjoint spectral pairs.
By a further degeneration in which distinct pairs may acquire a common index, we recover the principal Pfaffian expansion of the BKP $\tau$-function~\eqref{eq:BKP-JBE}. We then construct the vertex operator that generates the same $\tau$-function. For products of such operators, we give a non-crossing criterion for the combined coefficient matrix to remain TNNP.

\subsection{Hirota-type $N$-soliton solutions}\label{subsec:4.1}

We first consider a special case of the Pfaffian $\tau$-function~\eqref{eq:BKP-JBE} with $M=2N$ and $B=I_{2N}$. Then $\mathcal{B}=B^TJB=J$,
and by~\eqref{eq:BKP-tau-expansion} the $\tau$-function reduces to
\begin{equation}\label{eq:Hirota-Pfaffian}
\tau(t_1,t_3,t_5)=\operatorname{Pf}(J+E)
=\sum_{r=0}^{N}\sum_{\substack{I\subseteq[2N]\\ |I|=2r}}\operatorname{Pf}\left(J_{\{I\}}^{\{I\}}\right)\left(\prod_{\substack{i<j\\ i,j\in I}}K_{i,j}\right)e^{\sum_{i\in I}\xi_i},
\end{equation}
where
\[
E_{i,j}=K_{i,j}e^{\xi_i+\xi_j}\qquad\text{with}\qquad K_{i,j}=\frac{q_i-q_j}{q_i+q_j}.
\]

Since the matrix $J$ in~\eqref{eq:Jmatrix} is block diagonal with $N$ skew-symmetric $2\times2$ blocks, a principal Pfaffian of $J$ is nonzero only when the index set $I\subseteq[2N]$ is a union of the canonical pairs
\[
\{1,2\},\ \{3,4\},\ldots,\{2N-1,2N\}.
\]
For an index set of the form
\begin{equation}\label{eq:canonical-index-set}
I=\{2k_1-1,2k_1,\ldots,2k_r-1,2k_r\}, \qquad 1\leq k_1<\cdots<k_r\leq N,
\end{equation}
we have $\operatorname{Pf}\left(J_{\{I\}}^{\{I\}}\right)=1$, whereas all other principal Pfaffians of order $2r$ vanish.
For the index set~\eqref{eq:canonical-index-set}, the spectral factor in~\eqref{eq:Hirota-Pfaffian} can be decomposed as
\begin{equation}\label{eq:Hirota-K-factorization}
\prod_{\substack{i<j\\ i,j\in I}}K_{i,j}=\prod_{\nu=1}^{r}K_{2k_\nu-1,2k_\nu}\prod_{1\leq \mu<\nu\leq r}\Bigl(K_{2k_\mu-1,2k_\nu-1}K_{2k_\mu-1,2k_\nu}
K_{2k_\mu,2k_\nu-1}K_{2k_\mu,2k_\nu}\Bigr).
\end{equation}

We now identify the Pfaffian expansion~\eqref{eq:Hirota-Pfaffian} with the Prym $M$-theta function introduced in Subsection~\ref{subsec:2.2}. Let $q_1,\ldots,q_{2N}$ be nonzero spectral parameters with pairwise distinct squares. We set $g=N$ and parametrize the $k$-th canonical spectral pair by
\begin{equation}\label{eq:Hirota-nodal}
(q_{2k-1},q_{2k})=(\alpha_k,-\beta_k)\qquad\text{for} \qquad k=1,\ldots,N.
\end{equation}
Under this parametrization, we have
\[
K_{2k-1,2k}=\frac{q_{2k-1}-q_{2k}}{q_{2k-1}+q_{2k}}=\frac{\alpha_k+\beta_k}{\alpha_k-\beta_k},
\]
and the variables $z_k$ are defined by
\begin{equation}\label{eq:B-phase}
e^{2\pi iz_k}=K_{2k-1,2k}e^{\xi_{2k-1}+\xi_{2k}}.
\end{equation}

For $1\leq j<k\leq N$, let $C^B_{j,k}:=e^{2\pi i\widetilde{\Omega}^{B}_{j,k}}$ denote the
$B$-type cross-ratio of the $j$-th and $k$-th spectral pairs. The Prym period formula~\eqref{eq:B-period} then gives
\begin{equation}\label{eq:Hirota-B-cross-ratio}
C^B_{j,k}=K_{2j-1,2k-1}K_{2j-1,2k}K_{2j,2k-1}K_{2j,2k}.
\end{equation}

Let $\mathbf{m}=(m_1,\ldots,m_N)\in\{0,1\}^N$ be the characteristic vector of a subset of the canonical pairs. In terms of this vector, the $\tau$-function becomes
\begin{align}
\tau(t_1,t_3,t_5)&=\sum_{\mathbf{m}\in\{0,1\}^N}\prod_{k=1}^N\left(e^{2\pi iz_k}\right)^{m_k}\prod_{1\leq j<k\leq N}\left(C^B_{j,k}\right)^{m_jm_k}\nonumber\\
&=\sum_{\mathbf{m}\in\{0,1\}^N}\exp\left\{2\pi i\left(\sum_{1\leq j<k\leq N}m_jm_k\widetilde{\Omega}^{B}_{j,k}+\sum_{k=1}^N m_kz_k\right)\right\}=\widetilde{\vartheta}^{B}_N\left(\mathbf{z};\widetilde{\Omega}^{B}\right).\label{eq:Hirota-Prym}
\end{align}
Thus the Hirota-type $N$-soliton $\tau$-function is precisely the Prym $M$-theta function.

\begin{remark}
The canonical pairs $\{2k-1,2k\}$ may be replaced by any $N$ disjoint spectral pairs determined by a matrix $J_\pi$ as in Remark~\ref{rem:J-normalization}. The normalized $\tau$-function $\operatorname{Pf}(J_\pi+E)/\operatorname{Pf}(J_\pi)$ again has a $2^N$-term Prym $M$-theta expansion.
\end{remark}

We next consider the regularity of the canonical Hirota-type solution. Assume that the real spectral parameters are ordered as
\[
q_1^2>q_2^2>\cdots>q_{2N}^2>0.
\]
Then $K_{i,j}>0$ for $i<j$. It follows from~\eqref{eq:B-phase} and~\eqref{eq:Hirota-B-cross-ratio} that $e^{2\pi iz_k}>0$ and $C^B_{j,k}>0$
for $k=1,\ldots,N$ and $1\leq j<k\leq N$. This implies that every term in the Prym $M$-theta expansion is positive, so the
$\tau$-function is strictly positive for all $(t_1,t_3,t_5)\in\mathbb{R}^3$ and gives a regular $N$-soliton solution of the BKP equation (in agreement with Corollary~\ref{cor:BKP-regularity}, since $\mathcal{B}=J$ is TNNP).

In the next subsection, we consider a degeneration of the Prym $M$-theta function in which distinct spectral pairs may share indices and the $B$-type cross-ratios may vanish or take negative values.

\subsection{Degeneration of the Prym $M$-theta function}\label{subsec:4.2}

We now show that the Pfaffian $\tau$-function~\eqref{eq:BKP-JBE} arises as a degeneration of a Prym $M$-theta function.
We also determine the signs of the $B$-type cross-ratios from the relative ordering of the squared spectral parameters.

Let $\mathcal{B}=B^TJB$, where $B$ is a real $2N\times M$ matrix with $M\geq2N$. Take the spectral parameters to be real and nonzero, with the ordering
\[
q_1^2>q_2^2>\cdots>q_M^2>0.
\]
Each nonzero entry $\mathcal{B}_{i,j}$ with $i<j$ determines a spectral pair $\{q_i,q_j\}$. We define
\[
\mathcal{P}(\mathcal{B}):=\{(i,j):1\leq i<j\leq M,\ \mathcal{B}_{i,j}\neq0\},
\]
and list its elements in lexicographic order:
\[
\mathcal{P}(\mathcal{B})=\{(i_p,j_p):p=1,\ldots,\tilde{g}\},\qquad \tilde{g}:=|\mathcal{P}(\mathcal{B})|.
\]
Thus $\tilde{g}$ is the number of nonzero entries in the strictly upper triangular part of $\mathcal{B}$.

We regard these spectral pairs as limiting data for a Prym $M$-theta function with $g=\tilde{g}$. With all endpoints of the initial spectral pairs and their involutive images distinct, the singular limit of Subsection~\ref{subsec:2.2} gives the full $2^{\tilde{g}}$-term expansion~\eqref{eq:Prym-Mtheta}. In this finite sum, we then let
\begin{equation}\label{eq:general-nodal}
(\alpha_p,-\beta_p)\longrightarrow(q_{i_p},q_{j_p}),
\qquad p=1,\ldots,\tilde{g}.
\end{equation}
The limiting pairs and their involutive images may share endpoints.

For each spectral pair, we define
\begin{equation}\label{eq:phi}
\phi_p:=[q_{i_p},q_{j_p}]=\xi_{i_p}+\xi_{j_p},
\end{equation}
and choose a constant phase $\phi_p^0\in\mathbb{C}$ such that
\[
e^{\phi_p^0}=\mathcal{B}_{i_p,j_p}K_{i_p,j_p}.
\]
We set $\widetilde{\phi}_p:=\phi_p+\phi_p^0=2\pi iz_p$, and the single-pair terms in the Prym $M$-theta function expansion take the form
\begin{equation}\label{eq:single-pair-correspondence}
\sum_{p=1}^{\tilde{g}}e^{2\pi iz_p}=\sum_{p=1}^{\tilde{g}}\mathcal{B}_{i_p,j_p}K_{i_p,j_p} e^{\xi_{i_p}+\xi_{j_p}}.
\end{equation}
This reproduces the $|I|=2$ part of~\eqref{eq:BKP-tau-expansion}. The terms involving two or more spectral pairs also contain products of pairwise $B$-type cross-ratios, whose signs are determined by the ordering of the squared spectral parameters.

Let $1\leq p<q\leq\tilde{g}$, and suppose first that $\{i_p,j_p\}\cap\{i_q,j_q\}=\varnothing$. The Prym period formula~\eqref{eq:B-period} gives
\begin{equation}\label{eq:B-cross-decomposition}
C^B_{p,q}:=e^{2\pi i\widetilde{\Omega}^B_{p,q}}=C^+_{p,q}C^-_{p,q},
\end{equation}
where
\[
C^+_{p,q}=\frac{(\alpha_p-\alpha_q)(\beta_p-\beta_q)}{(\alpha_p-\beta_q)(\beta_p-\alpha_q)},
\qquad
C^-_{p,q}=\frac{(\alpha_p+\beta_q)(\beta_p+\alpha_q)}{(\alpha_p+\alpha_q)(\beta_p+\beta_q)}.
\]
Here $C^+_{p,q}$ is the ordinary cross-ratio of the ordered pairs $(\alpha_p,\beta_p)$ and $(\alpha_q,\beta_q)$, and $C^-_{p,q}$ is obtained by replacing the second ordered pair with $(-\beta_q,-\alpha_q)$.

The quotient of these two cross-ratios is
\begin{equation}\label{eq:squared-cross-ratio}
\widehat{C}_{p,q}:=\frac{C^+_{p,q}}{C^-_{p,q}}=
\frac{(\alpha_p^2-\alpha_q^2)(\beta_p^2-\beta_q^2)}
     {(\alpha_p^2-\beta_q^2)(\beta_p^2-\alpha_q^2)},
\end{equation}
so that
\[
C^B_{p,q}=\widehat{C}_{p,q}(C^-_{p,q})^2.
\]
Under~\eqref{eq:general-nodal}, $\widehat{C}_{p,q}$ tends to the ordinary cross-ratio of the squared spectral pairs $(q_{i_p}^2,q_{j_p}^2)$ and $(q_{i_q}^2,q_{j_q}^2)$, while $C^-_{p,q}$ tends to a real nonzero value (since the four spectral indices are distinct and the squared spectral parameters are pairwise distinct). It follows that, in the limit~\eqref{eq:general-nodal}, $C^B_{p,q}$ has the same sign as the ordinary cross-ratio of the squared spectral pairs; in particular, its sign depends only on the relative ordering of the squared spectral parameters.

\begin{definition}\label{def:crossing-nodal-pairs}
Let $\{q_{i_p},q_{j_p}\}$ and $\{q_{i_q},q_{j_q}\}$ be two spectral pairs with no common index. The pairs are \emph{crossing} if their squared spectral parameters alternate along the real line, and \emph{non-crossing} otherwise.
\end{definition}

Taking the limit~\eqref{eq:general-nodal} in~\eqref{eq:B-cross-decomposition} gives
\begin{equation}\label{eq:general-B-cross-ratio}
C^B_{p,q}
=K_{i_p,i_q}K_{i_p,j_q}K_{j_p,i_q}K_{j_p,j_q}.
\end{equation}
In this limit, each denominator factor in~\eqref{eq:B-cross-decomposition} tends to a nonzero value of the form $\pm(q_i+q_j)$.
Thus~\eqref{eq:general-B-cross-ratio} also gives the limiting value of $C^B_{p,q}$ when the two spectral pairs share an index.

\begin{proposition}\label{prop:B-cross-ratio-sign}
Let $1\leq p<q\leq\tilde{g}$. The $B$-type cross-ratio has the following sign properties.
\begin{enumerate}
\item[\textnormal{(i)}]
For non-crossing spectral pairs,
\[
i_p<j_p<i_q<j_q\quad\text{or}\quad i_p<i_q<j_q<j_p\quad\Rightarrow\quad C^B_{p,q}>0.
\]

\item[\textnormal{(ii)}]
For crossing spectral pairs,
\[
i_p<i_q<j_p<j_q \quad\Rightarrow\quad C^B_{p,q}<0.
\]

\item[\textnormal{(iii)}]
If $\{i_p,j_p\}\cap\{i_q,j_q\}\neq\varnothing$, then $C^B_{p,q}=0$.
\end{enumerate}
\end{proposition}

\begin{proof}
The spectral ordering gives $K_{i,j}>0$ for $i<j$, while $K_{j,i}=-K_{i,j}$. For spectral pairs with no common index, the lexicographic ordering implies $i_p<i_q$, so that $K_{i_p,i_q}$ and $K_{i_p,j_q}$ are positive. The product $K_{j_p,i_q}K_{j_p,j_q}$ is negative exactly when $i_q<j_p<j_q$, and positive otherwise.
This proves~(i) and~(ii). If the pairs share an index, the ordering $i_p\le i_q<j_q$ leaves three possibilities. By~\eqref{eq:B-cross-decomposition},
under the degeneration~\eqref{eq:general-nodal}, $C_{p,q}^{+}\to 0$ when $i_p=i_q$ or $j_p=j_q$, and $C_{p,q}^{-}\to 0$ when $j_p=i_q$. Thus the limiting value of $C_{p,q}^{B}$ is zero, proving~(iii).
\end{proof}

\begin{remark}
For two spectral pairs sharing an index, as in Proposition~\ref{prop:B-cross-ratio-sign}~\textnormal{(iii)}, the degeneration described above gives
\[
C^B_{p,q}\longrightarrow0,\qquad\operatorname{Im}\widetilde{\Omega}^B_{p,q}\longrightarrow+\infty.
\]
We take this limit term by term in the finite expansion~\eqref{eq:Prym-Mtheta}, writing each term as a product of phase factors and $B$-type cross-ratios.
Every term with $m_p=m_q=1$ contains the factor $C^B_{p,q}$ and vanishes in this limit.
\end{remark}

\begin{remark}\label{rem:B-cross-ratio-phase-shift}
For two real spectral pairs with four distinct endpoints, the KP cross-ratio in~\eqref{eq:Omega} differs from $1$. With the orientation used in~\cite{K:24}, it lies in $(0,1)$ for nested pairs (P-type) and in $(1,\infty)$ for separated pairs (O-type). For the BKP equation, the two factors in~\eqref{eq:B-cross-decomposition} can be reciprocals. Indeed, for any two disjoint spectral pairs,~\eqref{eq:general-B-cross-ratio} gives
\[
1-C^B_{p,q}=\frac{2(q_{i_p}+q_{j_p})(q_{i_q}+q_{j_q})(q_{i_p}q_{j_p}+q_{i_q}q_{j_q})}{(q_{i_p}+q_{i_q})(q_{i_p}+q_{j_q})(q_{j_p}+q_{i_q})(q_{j_p}+q_{j_q})}.
\]
Thus $C^B_{p,q}=1$ if and only if $q_{i_p}q_{j_p}+q_{i_q}q_{j_q}=0$. In this case the factor $(C^B_{p,q})^{m_pm_q}$ drops out of the Prym $M$-theta expansion.

For example, take $(q_1,q_2,q_3,q_4)=(6,4,3,-2)$ and let $\mathcal{B}_{1,4}=\mathcal{B}_{2,3}=1$ be the only nonzero upper triangular entries of $\mathcal{B}$. The nested pairs $\{1,4\}$ and $\{2,3\}$ satisfy $q_1q_4+q_2q_3=0$, and the two-soliton $\tau$-function factorizes as
\[
\tau=\left(1+2e^{\xi_1+\xi_4}\right)\left(1+\tfrac17 e^{\xi_2+\xi_3}\right).
\]
Both factors are positive, and each line soliton has zero phase shift.
\end{remark}

We now consider the terms involving two spectral pairs,
\begin{equation}\label{eq:two-pair-sum}
\sum_{1\leq p<q\leq\tilde{g}}
C^B_{p,q}e^{\widetilde{\phi}_p+\widetilde{\phi}_q}.
\end{equation}
Only terms involving spectral pairs with no common index contribute (see Proposition~\ref{prop:B-cross-ratio-sign}), and all terms with the same four-element index set $I$ share the exponential factor $e^{\sum_{i\in I}\xi_i}$.

\begin{proposition}\label{prop:two-pair-correspondence}
Let $I=\{a,b,c,d\}\subseteq[M]$ with $a<b<c<d$. The sum of the terms in~\eqref{eq:two-pair-sum} with spectral index set $I$ is given by
\begin{align*}
\sum_{\substack{1\leq p<q\leq\tilde{g}\\
\{i_p,j_p\}\sqcup\{i_q,j_q\}=I}}
C^B_{p,q}e^{\widetilde{\phi}_p+\widetilde{\phi}_q}&=
\bigl(\mathcal{B}_{a,b}\mathcal{B}_{c,d}
-\mathcal{B}_{a,c}\mathcal{B}_{b,d}
+\mathcal{B}_{a,d}\mathcal{B}_{b,c}\bigr)
\prod_{\substack{i<j\\i,j\in I}}K_{i,j}
\,e^{\sum_{i\in I}\xi_i}
\\
&=
\operatorname{Pf}\left(\mathcal{B}_{\{I\}}^{\{I\}}\right)
\prod_{\substack{i<j\\i,j\in I}}K_{i,j}
\,e^{\sum_{i\in I}\xi_i}.
\end{align*}
\end{proposition}

\begin{proof}
For each decomposition $\{i_p,j_p\}\sqcup\{i_q,j_q\}=I$ appearing in the sum, the definition of $\widetilde{\phi}_p$ gives
\[
e^{\widetilde{\phi}_p+\widetilde{\phi}_q}=\mathcal{B}_{i_p,j_p}\mathcal{B}_{i_q,j_q}K_{i_p,j_p}K_{i_q,j_q}\,e^{\xi_a+\xi_b+\xi_c+\xi_d}.
\]
Multiplying by $C^B_{p,q}$ in~\eqref{eq:general-B-cross-ratio} gives all six $K$-factors indexed by $I$, with the sign determined by Proposition~\ref{prop:B-cross-ratio-sign}.
Summing over the decompositions of $I$ gives
\[
\bigl(
\mathcal{B}_{a,b}\mathcal{B}_{c,d}-\mathcal{B}_{a,c}\mathcal{B}_{b,d}+\mathcal{B}_{a,d}\mathcal{B}_{b,c}\bigr)
\prod_{\substack{i<j\\i,j\in I}}K_{i,j}
\,e^{\xi_a+\xi_b+\xi_c+\xi_d}.
\]
The expression in parentheses is $\operatorname{Pf}\left(\mathcal{B}_{\{I\}}^{\{I\}}\right)$. Products involving zero entries of $\mathcal{B}$ do not contribute.
\end{proof}

The same argument gives the following general formula. For $1\leq p_1<\cdots<p_r\leq\tilde{g}$, set
\[
C^B_{p_1,\ldots,p_r}:=\prod_{1\leq\mu<\nu\leq r}C^B_{p_\mu,p_\nu},
\]
with the empty product equal to $1$.

\begin{proposition}\label{prop:general-pair-correspondence}
Let $I=\{a_1<\cdots<a_{2r}\}\subseteq[M]$ with $r\geq1$. For any decomposition
\[
I=\{a_1<\cdots<a_{2r}\}=\bigsqcup_{\nu=1}^r\{i_{p_\nu},j_{p_\nu}\},
\]
we have
\begin{align*}
C^B_{p_1,\ldots,p_r}e^{\sum_{\nu=1}^r\widetilde{\phi}_{p_\nu}}=(-1)^{\operatorname{cr}(p_1,\ldots,p_r)}\left(\prod_{\nu=1}^r\mathcal{B}_{i_{p_\nu},j_{p_\nu}}\right)\prod_{\substack{i<j\\i,j\in I}}K_{i,j}\,e^{\sum_{i\in I}\xi_i},
\end{align*}
where $\operatorname{cr}(p_1,\ldots,p_r)$ denotes the number of crossings among these spectral pairs.
The factor $(-1)^{\operatorname{cr}(p_1,\ldots,p_r)}$ is precisely the sign of the corresponding pairing in the Pfaffian expansion. Summing over all such decompositions of $I$, we have
\begin{align*}
\sum_{\substack{1\leq p_1<\cdots<p_r\leq\tilde{g}\\
\bigsqcup_{\nu=1}^r\{i_{p_\nu},j_{p_\nu}\}=I}}C^B_{p_1,\ldots,p_r}e^{\sum_{\nu=1}^r\widetilde{\phi}_{p_\nu}}=
\operatorname{Pf}\left(\mathcal{B}_{\{I\}}^{\{I\}}\right)\prod_{\substack{i<j\\i,j\in I}}K_{i,j}\,e^{\sum_{i\in I}\xi_i}.
\end{align*}
Products involving zero entries of $\mathcal{B}$ do not contribute to the Pfaffian expansion.
\end{proposition}

\begin{proof}
By the definition of $\widetilde{\phi}_p$, we have
\[
e^{\sum_{\nu=1}^r\widetilde{\phi}_{p_\nu}}=\left(\prod_{\nu=1}^r\mathcal{B}_{i_{p_\nu},j_{p_\nu}}K_{i_{p_\nu},j_{p_\nu}}\right)e^{\sum_{i\in I}\xi_i}.
\]
Multiplying by $C^B_{p_1,\ldots,p_r}$ supplies the factors between distinct spectral pairs via~\eqref{eq:general-B-cross-ratio}, giving exactly one $K$-factor for each unordered pair of indices in $I$. By Proposition~\ref{prop:B-cross-ratio-sign}, writing each factor with its smaller index first gives the overall sign $(-1)^{\operatorname{cr}(p_1,\ldots,p_r)}$, proving the first identity. Since every $K$-factor appears with its earlier index in $(i_{p_1},j_{p_1},\ldots,i_{p_r},j_{p_r})$ first, the reversed $K$-factors correspond precisely to the inversions of $(i_{p_1},j_{p_1},\ldots,i_{p_r},j_{p_r})$, so this is also the sign of the pairing in the Pfaffian expansion. Summing over all pairings of $I$ gives the second identity, since pairings involving a zero entry of $\mathcal{B}$ contribute zero.
\end{proof}

As a summary of the results in this subsection, we have the following theorem.
\begin{theorem}\label{thm:Pfaffian-Prym}
Let $B$ be a real $2N\times M$ matrix with $M\geq2N$, and set $\mathcal{B}=B^TJB$, which is an $M\times M$ skew-symmetric matrix. Assume that the real spectral parameters are ordered as
\[
q_1^2>q_2^2>\cdots>q_M^2>0.
\]
Define
\[
\mathcal{P}(\mathcal{B})=\{(i,j):1\leq i<j\leq M,\ \mathcal{B}_{i,j}\neq0\}=\{(i_p,j_p):p=1,\ldots,\tilde{g}\},
\]
where $\tilde{g}=|\mathcal{P}(\mathcal{B})|$ and the elements are ordered lexicographically.
Then the BKP $\tau$-function in~\eqref{eq:BKP-JBE} arises as a degeneration of the Prym $M$-theta function and has the expansion
\begin{align*}
\tau(t_1,t_3,t_5)
&=\sum_{r=0}^{N}
\sum_{\substack{I\subseteq[M]\\|I|=2r}}
\operatorname{Pf}\left(\mathcal{B}_{\{I\}}^{\{I\}}\right)
\left(\prod_{\substack{i<j\\i,j\in I}}K_{i,j}\right)
e^{\sum_{i\in I}\xi_i}
\\
&=\widetilde{\vartheta}^B_{\tilde{g}}
  (\mathbf{z};\widetilde{\Omega}^B)
=\sum_{\mathbf{m}\in\{0,1\}^{\tilde{g}}}
\exp\left\{2\pi i\left(
\sum_{1\leq p<q\leq\tilde{g}}
 m_pm_q\widetilde{\Omega}^B_{p,q}
+\sum_{p=1}^{\tilde{g}}m_pz_p
\right)\right\},
\end{align*}
where $2\pi iz_p=\widetilde{\phi}_p=\phi_p+\phi_p^0$ and
\begin{align*}
&\phi_p=[q_{i_p},q_{j_p}]=\xi_{i_p}+\xi_{j_p}=(q_{i_p}+q_{j_p})t_1+(q_{i_p}^3+q_{j_p}^3)t_3+(q_{i_p}^5+q_{j_p}^5)t_5,\\
&e^{\phi_p^0}=\mathcal{B}_{i_p,j_p}K_{i_p,j_p}\qquad\text{with}\qquad K_{i,j}=\frac{q_i-q_j}{q_i+q_j},\\
&e^{2\pi i\widetilde{\Omega}^B_{p,q}}=C^B_{p,q}=K_{i_p,i_q}K_{i_p,j_q}K_{j_p,i_q}K_{j_p,j_q}\qquad\text{for}\qquad 1\leq p<q\leq\tilde{g}.
\end{align*}
The limiting points in the Prym construction satisfy
\[
(\alpha_p,-\beta_p)=(q_{i_p},q_{j_p}),\qquad p=1,\ldots,\tilde{g}.
\]
When $C^B_{p,q}=0$, the Prym $M$-theta expression is understood as the termwise limit along~\eqref{eq:general-nodal}, in which every term with $m_p=m_q=1$ vanishes.
\end{theorem}

\begin{proof}
By Proposition~\ref{prop:B-cross-ratio-sign}, every term in the limiting Prym $M$-theta expansion containing two spectral pairs with a common index vanishes.
For each nonempty index set $I\subseteq[M]$ with $|I|$ even, Proposition~\ref{prop:general-pair-correspondence} identifies the sum of the terms with spectral index set $I$ as the principal Pfaffian term. Since $\mathcal{B}=B^TJB$ has rank at most $2N$, all principal Pfaffians of order greater than $2N$ vanish, so the limiting Prym $M$-theta expansion, including its constant term $1$, coincides with the expansion~\eqref{eq:BKP-tau-expansion} of the Pfaffian $\tau$-function.
\end{proof}

Notice that under the assumptions of Corollary~\ref{cor:BKP-regularity}, individual pairings in the Prym $M$-theta expansion may contribute with opposite signs, although their sum for each fixed index set $I$ is nonnegative.

We now illustrate Theorem~\ref{thm:Pfaffian-Prym} with two examples: a Hirota-type solution with disjoint spectral pairs, and an $N=2$, $M=4$ example with all six spectral pairs present.

\begin{example}\label{ex:H4}
Consider the Hirota-type four-soliton solution with $N=4$, $M=8$, and $B$ taken to be the $8\times8$ identity matrix $I_8$, for which
\[
\mathcal{B}=B^TJB=J=
\begin{pmatrix}
0&1&0&0&0&0&0&0\\
-1&0&0&0&0&0&0&0\\
0&0&0&1&0&0&0&0\\
0&0&-1&0&0&0&0&0\\
0&0&0&0&0&1&0&0\\
0&0&0&0&-1&0&0&0\\
0&0&0&0&0&0&0&1\\
0&0&0&0&0&0&-1&0
\end{pmatrix}.
\]
Its nonzero upper triangular entries give
\[
\mathcal{P}(\mathcal{B})=\{(1,2),(3,4),(5,6),(7,8)\},\qquad \tilde{g}=|\mathcal{P}(\mathcal{B})|=4.
\]
The base singular curve $\mathcal{C}_0$ has four singular points $\operatorname{Sing}(\mathcal{C}_0)=\{p_1,p_2,p_3,p_4\}$. The corresponding pairs of points in the Prym construction are
\[
\begin{aligned}
(\alpha_1,\beta_1)&=(q_1,-q_2),
&\qquad (\alpha_2,\beta_2)&=(q_3,-q_4),\\
(\alpha_3,\beta_3)&=(q_5,-q_6),
&\qquad (\alpha_4,\beta_4)&=(q_7,-q_8).
\end{aligned}
\]
The phases associated with these spectral pairs are
\[
\begin{aligned}
\phi_1&=[q_1,q_2]=\xi_1+\xi_2,
&\qquad \phi_2&=[q_3,q_4]=\xi_3+\xi_4,\\
\phi_3&=[q_5,q_6]=\xi_5+\xi_6,
&\qquad \phi_4&=[q_7,q_8]=\xi_7+\xi_8.
\end{aligned}
\]
We determine the constant phases from
\[
e^{\phi_p^0}=K_{2p-1,2p}\qquad\text{for}\qquad p=1,\ldots,4.
\]
The six $B$-type cross-ratios are
\[
\begin{aligned}
C^B_{1,2}
&=K_{1,3}K_{1,4}K_{2,3}K_{2,4},\qquad
&C^B_{1,3}&=K_{1,5}K_{1,6}K_{2,5}K_{2,6},\\
C^B_{1,4}
&=K_{1,7}K_{1,8}K_{2,7}K_{2,8},\qquad
&C^B_{2,3}&=K_{3,5}K_{3,6}K_{4,5}K_{4,6},\\
C^B_{2,4}
&=K_{3,7}K_{3,8}K_{4,7}K_{4,8},\qquad
&C^B_{3,4}&=K_{5,7}K_{5,8}K_{6,7}K_{6,8}.
\end{aligned}
\]
Then the Prym $M$-theta function can be written in terms of the shifted phases $\widetilde{\phi}_p=\phi_p+\phi_p^0$ as
\begin{align}
\widetilde{\vartheta}^{B}_4
={}&
1+\sum_{p=1}^{4}e^{\widetilde{\phi}_p}+\sum_{1\leq p<q\leq4}C^B_{p,q}e^{\widetilde{\phi}_p+\widetilde{\phi}_q}\nonumber\\
&+
\sum_{1\leq p<q<r\leq4}C^B_{p,q}C^B_{p,r}C^B_{q,r}e^{\widetilde{\phi}_p+\widetilde{\phi}_q+\widetilde{\phi}_r}+\left(\prod_{1\leq p<q\leq4}C^B_{p,q}\right)
e^{\widetilde{\phi}_1+\widetilde{\phi}_2+\widetilde{\phi}_3+\widetilde{\phi}_4}.
\label{eq:example-Hirota-g4}
\end{align}
Under the ordering $q_1^2>q_2^2>\cdots>q_8^2>0$, all $K_{i,j}$ with $i<j$ are positive. Thus all $2^4$ terms in~\eqref{eq:example-Hirota-g4} are positive for all $(t_1,t_3,t_5)\in\mathbb{R}^3$, and the soliton solution is regular.
\end{example}

We next take $N=2$ and $M=4$ with all six spectral pairs present. In this case $\tilde{g}=6$, and distinct spectral pairs can share an index.

\begin{example}\label{ex:D6}
Let $N=2$, $M=4$, and let
\[
\mathcal{B}=B^TJB=
\begin{pmatrix}
0&\mathcal{B}_{1,2}&\mathcal{B}_{1,3}&\mathcal{B}_{1,4}\\
-\mathcal{B}_{1,2}&0&\mathcal{B}_{2,3}&\mathcal{B}_{2,4}\\
-\mathcal{B}_{1,3}&-\mathcal{B}_{2,3}&0&\mathcal{B}_{3,4}\\
-\mathcal{B}_{1,4}&-\mathcal{B}_{2,4}&-\mathcal{B}_{3,4}&0
\end{pmatrix},
\]
where $\mathcal{B}_{i,j}\neq0$ for $1\leq i<j\leq4$. Then we have
\[
\mathcal{P}(\mathcal{B})=\{(1,2),(1,3),(1,4),(2,3),(2,4),(3,4)\},\qquad\tilde{g}=|\mathcal{P}(\mathcal{B})|=6.
\]
For the $p$-th pair $(i_p,j_p)$ in the above list, the limiting points in the Prym construction are
\[
(\alpha_p,\beta_p)=(q_{i_p},-q_{j_p}),
\qquad p=1,\ldots,6.
\]
The corresponding phase $\phi_p$ and constant phase $\phi_p^0$ are given by
\[
\phi_p=[q_{i_p},q_{j_p}]=\xi_{i_p}+\xi_{j_p},
\qquad
e^{\phi_p^0}=\mathcal{B}_{i_p,j_p}K_{i_p,j_p},
\qquad p=1,\ldots,6.
\]
The only nonzero $B$-type cross-ratios are
\[
C^B_{1,6}=K_{1,3}K_{1,4}K_{2,3}K_{2,4},\qquad
C^B_{2,5}=K_{1,2}K_{1,4}K_{3,2}K_{3,4},\qquad
C^B_{3,4}=K_{1,2}K_{1,3}K_{4,2}K_{4,3}.
\]
Under the ordering $q_1^2>q_2^2>q_3^2>q_4^2>0$, the non-crossing pairings give $C^B_{1,6}>0$ and $C^B_{3,4}>0$, and the crossing pairing gives $C^B_{2,5}<0$.

The remaining twelve cross-ratios tend to zero because the corresponding spectral pairs share an index. For each such $(p,q)$, it follows that
\[
\operatorname{Im}\widetilde{\Omega}^{B}_{p,q}\longrightarrow+\infty.
\]
All terms involving three or more spectral pairs vanish because at least two of those pairs share an index. The $\tau$-function associated with $\mathcal{B}$ can then be expressed in terms of the degenerate Prym $M$-theta function as
\begin{align}\label{eq:example-degenerate-g6}
\tau(t_1,t_3,t_5)
=\widetilde{\vartheta}^{B}_6
={}&1+\sum_{p=1}^{6}e^{\widetilde{\phi}_p}
+C^B_{1,6}e^{\widetilde{\phi}_1+\widetilde{\phi}_6}
+C^B_{2,5}e^{\widetilde{\phi}_2+\widetilde{\phi}_5}
+C^B_{3,4}e^{\widetilde{\phi}_3+\widetilde{\phi}_4},
\end{align}
where $\widetilde{\phi}_p=\phi_p+\phi_p^0$. Notice that
\[
\phi_1+\phi_6=\phi_2+\phi_5=\phi_3+\phi_4
=\xi_1+\xi_2+\xi_3+\xi_4.
\]
The three quadratic terms in~\eqref{eq:example-degenerate-g6} then combine as
\begin{align*}
& C^B_{1,6}e^{\widetilde{\phi}_1+\widetilde{\phi}_6}
+C^B_{2,5}e^{\widetilde{\phi}_2+\widetilde{\phi}_5}
+C^B_{3,4}e^{\widetilde{\phi}_3+\widetilde{\phi}_4}\\
&\qquad\qquad=\left(
\mathcal{B}_{1,2}\mathcal{B}_{3,4}
-\mathcal{B}_{1,3}\mathcal{B}_{2,4}
+\mathcal{B}_{1,4}\mathcal{B}_{2,3}
\right)
\left(\prod_{1\leq i<j\leq4}K_{i,j}\right)
e^{\xi_1+\xi_2+\xi_3+\xi_4}.
\end{align*}
Since $\operatorname{Pf}(\mathcal{B})=\mathcal{B}_{1,2}\mathcal{B}_{3,4}-\mathcal{B}_{1,3}\mathcal{B}_{2,4}+\mathcal{B}_{1,4}\mathcal{B}_{2,3}$, equation~\eqref{eq:example-degenerate-g6} coincides with the principal Pfaffian expansion~\eqref{eq:BKP-tau-expansion}.
\end{example}

\subsection{Vertex operator construction of the BKP solitons}\label{subsec:4.3}

It is well known that soliton solutions of the BKP hierarchy can be constructed using vertex operators~\cite{DJKM:1982IV}. In this subsection, we give a vertex operator representation of the degenerate Prym $M$-theta function of Subsection~\ref{subsec:4.2}. We then characterize when products of these operators preserve the TNNP property of the associated coefficient matrices, which gives a sufficient condition for the resulting BKP soliton solutions to be regular.

Let $\mathbf{t}=(t_1,t_3,t_5,\ldots)$ denote the odd time variables of the BKP hierarchy, and let $q_1,\ldots,q_M$ be real spectral parameters with $q_1^2>\cdots>q_M^2>0$ as in Subsection~\ref{subsec:4.2}. For each spectral pair $\{q_i,q_j\}$, we introduce the vertex operator 
\begin{equation}\label{eq:BKP-vertex}
X(q_i,q_j)=e^{\varphi_B(\mathbf{t},q_i,q_j)}e^{-\varphi_B(\widetilde{\partial}_B,q_i^{-1},q_j^{-1})},
\end{equation}
where
\[
\varphi_B(\mathbf{t},q_i,q_j):=\sum_{n=0}^{\infty}\left(q_i^{2n+1}+q_j^{2n+1}\right)t_{2n+1},\qquad
\widetilde{\partial}_B:=\left(2\partial_{t_1},\frac{2}{3}\partial_{t_3},\frac{2}{5}\partial_{t_5},\ldots\right).
\]

In the notation of~\cite[Section~3]{Tu:07}, we have $X(q_i,q_j)=X_B(-q_i,q_j)$. These operators satisfy the following product formula.
\begin{lemma}\label{lem:BKP-X}
For two spectral pairs $\{q_i,q_j\}$ and $\{q_k,q_l\}$, we have
\begin{equation*}
X(q_i,q_j)X(q_k,q_l)=C^B_{[(i,j),(k,l)]}:X(q_i,q_j)X(q_k,q_l):,
\end{equation*}
where the coefficient $C^B_{[(i,j),(k,l)]}$ is given by
\begin{equation*}
C^B_{[(i,j),(k,l)]}=K_{i,k}K_{i,l}K_{j,k}K_{j,l}=\frac{(q_i-q_k)(q_i-q_l)(q_j-q_k)(q_j-q_l)}{(q_i+q_k)(q_i+q_l)(q_j+q_k)(q_j+q_l)}.
\end{equation*}
Here $:\cdot:$ denotes the normal ordering, i.e., all differential operators are moved to the right of the multiplication operators. For example, the contribution of $q_i$ and $q_k$ to the normal ordering factor is
\[
\exp\!\left(-2\sum_{n=0}^{\infty}\frac{(q_k/q_i)^{2n+1}}{2n+1}\right)=\frac{q_i-q_k}{q_i+q_k}=K_{i,k}\qquad\text{for}\qquad |q_k|<|q_i|.
\]
For any finite product of these operators, the normal ordering factors are computed by analytic continuation as rational functions of independent spectral variables and then evaluated at the given spectral values. In particular, 
\begin{align*}
X(q_i,q_j)X(q_k,q_l)&=X(q_k,q_l)X(q_i,q_j),\\
X(q_i,q_j)X(q_k,q_l)&=0,\qquad\text{if}\quad\{i,j\}\cap\{k,l\}\neq\varnothing.
\end{align*}
\end{lemma}

For the spectral pairs $(i_p,j_p)\in\mathcal{P}(\mathcal{B})$ introduced in Subsection~\ref{subsec:4.2}, Lemma~\ref{lem:BKP-X} gives
\[
C^B_{[(i_p,j_p),(i_q,j_q)]}=C^B_{p,q},\qquad 1\leq p<q\leq\tilde{g}.
\]
By Proposition~\ref{prop:B-cross-ratio-sign}, these normal ordering factors are positive for non-crossing spectral pairs, negative for crossing pairs, and zero when the pairs share an index. We define the vertex operator associated with $\mathcal{B}$ by
\begin{equation}\label{eq:VB}
V[\mathcal{B}]:=\exp\left(\sum_{p=1}^{\tilde{g}}\mathcal{B}_{i_p,j_p}K_{i_p,j_p}X(q_{i_p},q_{j_p})\right)
=\prod_{p=1}^{\tilde{g}}\left(1+\mathcal{B}_{i_p,j_p}K_{i_p,j_p}X(q_{i_p},q_{j_p})\right).
\end{equation}

\begin{remark}
Although the spectral pairs indexed by $\mathcal{P}(\mathcal{B})$ may share indices, Lemma~\ref{lem:BKP-X} shows that the associated vertex operators commute and satisfy $X(q_{i_p},q_{j_p})^2=0$. Thus the exponential in~\eqref{eq:VB} reduces to a finite product of linear factors.
\end{remark}

Throughout this subsection, we evaluate $V[\mathcal{B}]\cdot1$ in the full BKP hierarchy and then set $t_{2n+1}=0$ for $n\geq3$, under which $\varphi_B(\mathbf{t},q_i,q_j)$ reduces to $\xi_i+\xi_j$. The vertex operator construction gives the following expression for the degenerate Prym $M$-theta function.
\begin{proposition}\label{prop:vertex-Prym}
With $\mathbf{z}$ and $\widetilde{\Omega}^B$ as in Theorem~\ref{thm:Pfaffian-Prym}, we have
\[
\tau(t_1,t_3,t_5)=\widetilde{\vartheta}^{B}_{\tilde{g}}(\mathbf{z};\widetilde{\Omega}^{B})=V[\mathcal{B}]\cdot1.
\]
\end{proposition}

\begin{proof}
It follows from Theorem~\ref{thm:Pfaffian-Prym} that the limiting Prym $M$-theta function has the expansion
\begin{equation*}
\tau(t_1,t_3,t_5)
=\widetilde{\vartheta}^{B}_{\tilde{g}}(\mathbf{z};\widetilde{\Omega}^{B})
=1+\sum_{p=1}^{\tilde{g}}e^{\widetilde{\phi}_p}+\sum_{1\leq p<q\leq\tilde{g}}C^B_{p,q}e^{\widetilde{\phi}_p+\widetilde{\phi}_q}+\cdots .
\end{equation*}
For $p=1,\ldots,\tilde{g}$, we have
\[
e^{\widetilde{\phi}_p}=\mathcal{B}_{i_p,j_p}K_{i_p,j_p}e^{\xi_{i_p}+\xi_{j_p}}=\mathcal{B}_{i_p,j_p}K_{i_p,j_p}X(q_{i_p},q_{j_p})\cdot1.
\]
For $1\leq p<q\leq\tilde{g}$, normal ordering supplies precisely the interaction factor $C^B_{p,q}$ in the Prym expansion, and Lemma~\ref{lem:BKP-X} gives
\begin{align*}
C^B_{p,q}e^{\widetilde{\phi}_p+\widetilde{\phi}_q}
&=\mathcal{B}_{i_p,j_p}\mathcal{B}_{i_q,j_q}K_{i_p,j_p}K_{i_q,j_q}C^B_{p,q}e^{\phi_p+\phi_q}\\
&=\mathcal{B}_{i_p,j_p}\mathcal{B}_{i_q,j_q}K_{i_p,j_p}K_{i_q,j_q}X(q_{i_p},q_{j_p})X(q_{i_q},q_{j_q})\cdot1.
\end{align*}
If the two spectral pairs share an index, both sides vanish.
More generally, for $1\leq p_1<\cdots<p_r\leq\tilde{g}$, normal ordering the product introduces one factor $C^B_{p_\mu,p_\nu}$ for each $\mu<\nu$ and gives
\[
C^B_{p_1,\ldots,p_r}e^{\sum_{k=1}^{r}\widetilde{\phi}_{p_k}}=
\left[\prod_{k=1}^{r}\left(\mathcal{B}_{i_{p_k},j_{p_k}}K_{i_{p_k},j_{p_k}}X(q_{i_{p_k}},q_{j_{p_k}})\right)\right]\cdot1.
\]
The proposition follows by summing these identities over all subsets of $\{1,\ldots,\tilde{g}\}$, with the empty subset contributing $1$, and using~\eqref{eq:VB}.
\end{proof}

Combining Theorem~\ref{thm:Pfaffian-Prym} and Proposition~\ref{prop:vertex-Prym}, we obtain the following main theorem.
\begin{theorem}\label{thm:main}
Under the assumptions of Theorem~\ref{thm:Pfaffian-Prym}, the Pfaffian $\tau$-function~\eqref{eq:BKP-JBE} of the BKP equation can be written as
\[
\tau(t_1,t_3,t_5)
=\sum_{r=0}^{N}\sum_{\substack{I\subseteq[M]\\ |I|=2r}}\operatorname{Pf}\left(\mathcal{B}_{\{I\}}^{\{I\}}\right)\left(\prod_{\substack{i<j\\ i,j\in I}}K_{i,j}\right)e^{\sum_{i\in I}\xi_i}
=\widetilde{\vartheta}^{B}_{\tilde{g}}(\mathbf{z};\widetilde{\Omega}^{B})
=V[\mathcal{B}]\cdot1,
\]
where $\mathcal{B}=B^TJB$ is an $M\times M$ skew-symmetric matrix with $M\geq2N$, $\tilde{g}=|\mathcal{P}(\mathcal{B})|$, and
$\widetilde{\vartheta}^{B}_{\tilde{g}}$ denotes the degenerate Prym $M$-theta function with parameters $(\mathbf{z},\widetilde{\Omega}^{B})$ specified in Theorem~\ref{thm:Pfaffian-Prym}.
\end{theorem}

By Corollary~\ref{cor:BKP-regularity}, $V[\mathcal B]\cdot1$ gives a regular BKP soliton solution whenever $\mathcal B$ is TNNP. We now consider products of these vertex operators and the corresponding coefficient matrices.

For $k=1,\ldots,L$, let $\mathcal B^{(k)}=(B^{(k)})^TJB^{(k)}$, where $B^{(k)}\in\mathbb R^{2N_k\times M_k}$ and $M_k\geq2N_k$. The spectral pairs of $\mathcal B^{(k)}$ are indexed by
\[
\mathcal P(\mathcal B^{(k)})
=\{(i,j):1\leq i<j\leq M_k,\ \mathcal B^{(k)}_{i,j}\neq0\}.
\]
Choose real spectral parameters $q_1^{(k)},\ldots,q_{M_k}^{(k)}$ with
\[
(q_1^{(k)})^2>\cdots>(q_{M_k}^{(k)})^2>0.
\]
Each $(i,j)\in\mathcal P(\mathcal B^{(k)})$ determines the spectral pair $\{q_i^{(k)},q_j^{(k)}\}$ used to construct $V[\mathcal B^{(k)}]$ in~\eqref{eq:VB}. The associated $\tau$-function is
\[
\tau_{\mathcal B^{(k)}}(t_1,t_3,t_5)=V[\mathcal B^{(k)}]\cdot1.
\]

Assume that spectral parameters from different lists have distinct squares, and set $N=N_1+\cdots+N_L$ and $M=M_1+\cdots+M_L$. The product of the vertex operators generates the $\tau$-function
\begin{equation}\label{eq:BKP-tau-VO-product}
\tau_{\mathcal B^{(1)},\ldots,\mathcal B^{(L)}}(t_1,t_3,t_5)=V[\mathcal B^{(1)}]\cdots V[\mathcal B^{(L)}]\cdot1.
\end{equation}

Let $\mathcal I[\mathcal B^{(1)}],\ldots,\mathcal I[\mathcal B^{(L)}]$ be a partition of $[M]$ with $|\mathcal I[\mathcal B^{(k)}]|=M_k$.
For each $k$, assign the ordered spectral parameters of $\mathcal B^{(k)}$ to the indices in $\mathcal I[\mathcal B^{(k)}]$ in increasing order. Ordering the combined list by decreasing squares gives
\[
(q_1,\ldots,q_M)\qquad\text{with}\qquad q_1^2>\cdots>q_M^2>0,
\]
and induces a bijection
\[
\rho:\bigsqcup_{k=1}^{L}\mathcal I[\mathcal B^{(k)}]
\longrightarrow[M].
\]
Since both the individual lists and the combined list are ordered by decreasing squares, $\rho$ preserves the order within each
$\mathcal I[\mathcal B^{(k)}]$. Set $\widehat{\mathcal I}[\mathcal B^{(k)}]:=\rho(\mathcal I[\mathcal B^{(k)}])$, and denote the corresponding index set of spectral pairs in the combined list by $\widehat{\mathcal P}(\mathcal B^{(k)})$.

\begin{definition}\label{def:direct-sum}
We write
\[
\widehat{\bigoplus}_{k=1}^{L}\mathcal B^{(k)}
\]
for the $M\times M$ skew-symmetric matrix obtained by placing each $\mathcal B^{(k)}$ in the rows and columns indexed by $\widehat{\mathcal I}[\mathcal B^{(k)}]$, taken in increasing order, and setting all remaining entries to zero.
\end{definition}

The spectral pairs of this matrix are indexed by
\[
\mathcal P\left(\widehat{\bigoplus}_{k=1}^{L}\mathcal B^{(k)}\right)
=\bigsqcup_{k=1}^{L}\widehat{\mathcal P}(\mathcal B^{(k)}).
\]
Moreover, the reordered direct sum admits the factorization $\widehat{\bigoplus}_{k=1}^{L}\mathcal B^{(k)}=B^TJB$, where $B\in\mathbb R^{2N\times M}$ is obtained by placing the matrices $B^{(k)}$ in disjoint row blocks and in the corresponding reordered columns, with zeros elsewhere. Each nonzero upper triangular entry retains its ordered spectral pair and therefore contributes the same term to the exponent in~\eqref{eq:VB}. Since the elementary vertex operators commute, we have
\begin{equation}\label{eq:BKP-VO-direct-sum}
V[\mathcal B^{(1)}]\cdots V[\mathcal B^{(L)}]=V\!\left[\widehat{\bigoplus}_{k=1}^{L}\mathcal B^{(k)}\right].
\end{equation}
Because the BKP Pfaffian $\tau$-function is already in Gram-type form, each coefficient in~\eqref{eq:BKP-VO-direct-sum} depends only on the corresponding matrix entry and its spectral pair, giving an exact equality. In contrast, converting the Wronskian $\tau$-function to Gram-type form in the KP construction of~\cite[Section~5.2]{HY:24} introduces additional factors in the $\kappa$-direct sum involving the pivot parameters of the other matrices, so the two constructions generally differ in the soliton phases and agree only up to topological equivalence.

An ordinary block-diagonal direct sum of two TNNP matrices is again TNNP~\cite{Chang:25}. We ask when this property survives reordering the indices according to the combined spectral order. This leads to the following non-crossing condition.
\begin{definition}\label{def:NC}
Two matrices $\mathcal B^{(a)}$ and $\mathcal B^{(b)}$ with $a\neq b$ are \emph{non-crossing} if no spectral pair indexed by
$\widehat{\mathcal P}(\mathcal B^{(a)})$ crosses a spectral pair indexed by $\widehat{\mathcal P}(\mathcal B^{(b)})$ (see Definition~\ref{def:crossing-nodal-pairs}).
\end{definition}

Then we have the following lemma.
\begin{lemma}\label{lem:BKP-cross-block-factors}
Let $(i,j)\in\widehat{\mathcal P}(\mathcal B^{(a)})$ and $(k,l)\in\widehat{\mathcal P}(\mathcal B^{(b)})$ with $a\neq b$.
The corresponding vertex operators satisfy
\[
X(q_i,q_j)X(q_k,q_l)=\frac{(q_i-q_k)(q_i-q_l)(q_j-q_k)(q_j-q_l)}{(q_i+q_k)(q_i+q_l)(q_j+q_k)(q_j+q_l)}
:X(q_i,q_j)X(q_k,q_l):.
\]
The cross-ratio factor is positive if $\mathcal B^{(a)}$ and $\mathcal B^{(b)}$ are non-crossing.
\end{lemma}

\begin{proof}
The product formula follows from Lemma~\ref{lem:BKP-X}, and the cross-ratio factor is symmetric in the two spectral pairs. Since $a\neq b$, the index sets $\widehat{\mathcal I}[\mathcal B^{(a)}]$ and $\widehat{\mathcal I}[\mathcal B^{(b)}]$ are disjoint, so the two pairs share no index. If $\mathcal B^{(a)}$ and $\mathcal B^{(b)}$ are non-crossing, the factor is therefore positive by Proposition~\ref{prop:B-cross-ratio-sign}~\textnormal{(i)}.
\end{proof}

Fix an index set $I\subseteq[M]$ for which at least one pairing contributes to the expansion of~\eqref{eq:BKP-tau-VO-product}, and set $I_k=I\cap\widehat{\mathcal I}[\mathcal B^{(k)}]$.
For every such pairing, the product of the cross-ratio factors from Lemma~\ref{lem:BKP-cross-block-factors} is
\[
\prod_{1\leq a<b\leq L}\ \prod_{x\in I_a,\,y\in I_b}K_{x,y}.
\]
This factor is common to all contributing pairings of $I$ and is positive when the matrices are mutually non-crossing.

\begin{proposition}\label{pro:V1K}
Let $\mathcal B^{(1)},\ldots,\mathcal B^{(L)}$ be TNNP coefficient matrices. Then $\widehat{\bigoplus}_{k=1}^{L}\mathcal B^{(k)}$ is TNNP
\emph{if and only if} the matrices $\mathcal B^{(k)}$ are mutually non-crossing. Under these conditions, the $\tau$-function in~\eqref{eq:BKP-tau-VO-product} gives a regular BKP soliton solution.
\end{proposition}

\begin{proof}
Set $\mathcal B=\widehat{\bigoplus}_{k=1}^{L}\mathcal B^{(k)}$ and suppose first that the matrices are mutually non-crossing.
For an even subset $I\subseteq[M]$, set $I_k=I\cap\widehat{\mathcal I}[\mathcal B^{(k)}]$. Since all entries between distinct blocks vanish, every pairing of $I$ with a nonzero contribution consists of pairs from $\bigsqcup_{k=1}^{L}\widehat{\mathcal P}(\mathcal B^{(k)})$ and hence restricts to a pairing of each $I_k$. In particular, there is no such pairing if some $I_k$ has odd cardinality. By mutual non-crossing, all crossings occur within the restricted pairings. The crossing sign rule of Proposition~\ref{prop:general-pair-correspondence} then shows that the sign of the full pairing is the product of their signs. Summing over the contributing pairings gives
\[
\operatorname{Pf}\bigl(\mathcal B_{\{I\}}^{\{I\}}\bigr)=
\begin{cases}
\displaystyle\prod_{k=1}^{L}
\operatorname{Pf}\bigl(\mathcal B_{\{I_k\}}^{\{I_k\}}\bigr),
    & \text{if every $I_k$ has even cardinality},\\
0, & \text{otherwise}.
\end{cases}
\]
Since the relative order within each $\widehat{\mathcal I}[\mathcal B^{(k)}]$ is preserved, each factor $\operatorname{Pf}(\mathcal B_{\{I_k\}}^{\{I_k\}})$ is a principal Pfaffian of $\mathcal B^{(k)}$ and is therefore nonnegative by the TNNP assumption. Thus $\mathcal B$ is TNNP.

Conversely, suppose that $(a,c)$ and $(b,d)$ are crossing spectral pairs from distinct coefficient matrices, with $a<b<c<d$. For $I=\{a,b,c,d\}$, the other two pairings each involve entries between the two blocks, so the principal Pfaffian reduces to
\[
\operatorname{Pf}\bigl(\mathcal B_{\{I\}}^{\{I\}}\bigr)=-\mathcal B_{a,c}\mathcal B_{b,d}<0,
\]
where both factors are positive because they are nonzero upper triangular entries of TNNP matrices.

By~\eqref{eq:BKP-VO-direct-sum} and Theorem~\ref{thm:main}, $\mathcal B$ is the coefficient matrix of the $\tau$-function in~\eqref{eq:BKP-tau-VO-product}. When $\mathcal B$ is TNNP, regularity follows from Corollary~\ref{cor:BKP-regularity}.
\end{proof}

The equivalence in Proposition~\ref{pro:V1K} concerns the TNNP property of $\widehat{\bigoplus}_{k=1}^{L}\mathcal B^{(k)}$. If two of the matrices cross, this matrix has a negative principal Pfaffian, so by the proof of Proposition~\ref{prop:BKP-odd-time-positivity} the extension of the $\tau$-function in~\eqref{eq:BKP-tau-VO-product} to the first $M$ odd time variables takes a negative value. For the BKP equation in $(t_1,t_3,t_5)$, the non-crossing condition is a sufficient condition for regularity.

\begin{example}\label{ex:BKP-VO-product}
Consider two coefficient matrices $\mathcal B^{(1)}$ and $\mathcal B^{(2)}$
whose reordered index sets in the combined spectral ordering $q_1^2>\cdots>q_7^2>0$ are
\[
\widehat{\mathcal I}[\mathcal B^{(1)}]=\{1,2,6,7\},
\qquad
\widehat{\mathcal I}[\mathcal B^{(2)}]=\{3,4,5\}.
\]
As a concrete example, take the reordered index sets of spectral pairs
\begin{equation}\label{eq:BKP-VO-example-pairs}
\widehat{\mathcal P}(\mathcal B^{(1)})
=\{(1,2),(1,6),(2,7),(6,7)\},
\qquad
\widehat{\mathcal P}(\mathcal B^{(2)})
=\{(3,4),(3,5),(4,5)\}.
\end{equation}
These index sets are realized by the skew-symmetric coefficient matrices
\[
\mathcal B^{(1)}=
\begin{pmatrix}
0 & \mathcal B^{(1)}_{1,2} & \mathcal B^{(1)}_{1,3} & 0\\
-\mathcal B^{(1)}_{1,2} & 0 & 0 & \mathcal B^{(1)}_{2,4}\\
-\mathcal B^{(1)}_{1,3} & 0 & 0 & \mathcal B^{(1)}_{3,4}\\
0 & -\mathcal B^{(1)}_{2,4} & -\mathcal B^{(1)}_{3,4} & 0
\end{pmatrix},
\qquad
\mathcal B^{(2)}=
\begin{pmatrix}
0 & \mathcal B^{(2)}_{1,2} & \mathcal B^{(2)}_{1,3}\\
-\mathcal B^{(2)}_{1,2} & 0 & \mathcal B^{(2)}_{2,3}\\
-\mathcal B^{(2)}_{1,3} & -\mathcal B^{(2)}_{2,3} & 0
\end{pmatrix},
\]
where all the indicated nonzero upper triangular entries are positive. Assume also that
\[
\operatorname{Pf}(\mathcal B^{(1)})
=\mathcal B^{(1)}_{1,2}\mathcal B^{(1)}_{3,4}
-\mathcal B^{(1)}_{1,3}\mathcal B^{(1)}_{2,4}\geq0.
\]
Then both matrices are TNNP. From these nonzero entries, we construct the associated vertex operators
\begin{align*}
V[\mathcal B^{(1)}]
&=\exp\Bigl(
  \mathcal B^{(1)}_{1,2}K_{1,2}X(q_1,q_2)
 +\mathcal B^{(1)}_{1,3}K_{1,6}X(q_1,q_6)
 +\mathcal B^{(1)}_{2,4}K_{2,7}X(q_2,q_7)
 +\mathcal B^{(1)}_{3,4}K_{6,7}X(q_6,q_7)
 \Bigr),\\
V[\mathcal B^{(2)}]
&=\exp\Bigl(
  \mathcal B^{(2)}_{1,2}K_{3,4}X(q_3,q_4)
 +\mathcal B^{(2)}_{1,3}K_{3,5}X(q_3,q_5)
 +\mathcal B^{(2)}_{2,3}K_{4,5}X(q_4,q_5)
 \Bigr).
\end{align*}
Applying these operators yields the $\tau$-functions $\tau_{\mathcal B^{(k)}}(t_1,t_3,t_5)=V[\mathcal B^{(k)}]\cdot 1$, i.e.,
\begin{align*}
\tau_{\mathcal B^{(1)}}(t_1,t_3,t_5)
&=1+\mathcal B^{(1)}_{1,2}K_{1,2}e^{\xi_1+\xi_2}
    +\mathcal B^{(1)}_{1,3}K_{1,6}e^{\xi_1+\xi_6}
    +\mathcal B^{(1)}_{2,4}K_{2,7}e^{\xi_2+\xi_7}
    +\mathcal B^{(1)}_{3,4}K_{6,7}e^{\xi_6+\xi_7}\\
&\quad+\bigl(
    \mathcal B^{(1)}_{1,2}\mathcal B^{(1)}_{3,4}
   -\mathcal B^{(1)}_{1,3}\mathcal B^{(1)}_{2,4}
    \bigr)
    \left(\prod_{\substack{i<j\\i,j\in\{1,2,6,7\}}}K_{i,j}\right)
    e^{\xi_1+\xi_2+\xi_6+\xi_7},\\
\tau_{\mathcal B^{(2)}}(t_1,t_3,t_5)
&=1+\mathcal B^{(2)}_{1,2}K_{3,4}e^{\xi_3+\xi_4}
    +\mathcal B^{(2)}_{1,3}K_{3,5}e^{\xi_3+\xi_5}
    +\mathcal B^{(2)}_{2,3}K_{4,5}e^{\xi_4+\xi_5}.
\end{align*}
For $\tau_{\mathcal B^{(1)}}$, the non-crossing pairing $\{(1,2),(6,7)\}$ and the crossing pairing $\{(1,6),(2,7)\}$
have the same phase $\xi_1+\xi_2+\xi_6+\xi_7$, so their contributions combine in the last term.

The product of the two vertex operators generates
\begin{equation}\label{eq:B1B2}
\tau_{\mathcal B^{(1)},\mathcal B^{(2)}}(t_1,t_3,t_5)=V[\mathcal B^{(1)}]\cdot V[\mathcal B^{(2)}]\cdot1.
\end{equation}
Since all the operators $X(q_i,q_j)$ commute, we can combine the two
exponentials as
\begin{align*}
V[\mathcal B^{(1)}]\cdot V[\mathcal B^{(2)}]
&=\exp\Bigl(
  \mathcal B^{(1)}_{1,2}K_{1,2}X(q_1,q_2)
 +\mathcal B^{(1)}_{1,3}K_{1,6}X(q_1,q_6)
 +\mathcal B^{(1)}_{2,4}K_{2,7}X(q_2,q_7)
 +\mathcal B^{(1)}_{3,4}K_{6,7}X(q_6,q_7)\\
&\qquad\quad
 +\mathcal B^{(2)}_{1,2}K_{3,4}X(q_3,q_4)
 +\mathcal B^{(2)}_{1,3}K_{3,5}X(q_3,q_5)
 +\mathcal B^{(2)}_{2,3}K_{4,5}X(q_4,q_5)
 \Bigr)\\
&=V\!\left[\mathcal B^{(1)}\widehat{\bigoplus}\mathcal B^{(2)}\right],
\end{align*}
in agreement with~\eqref{eq:BKP-VO-direct-sum}. By Theorem~\ref{thm:main}, the coefficient matrix of the $\tau$-function~\eqref{eq:B1B2} is
\[
\mathcal B^{(1)}\widehat{\bigoplus}\mathcal B^{(2)}
=
\begin{pmatrix}
0 & \mathcal B^{(1)}_{1,2} & 0 & 0 & 0 & \mathcal B^{(1)}_{1,3} & 0\\
-\mathcal B^{(1)}_{1,2} & 0 & 0 & 0 & 0 & 0 & \mathcal B^{(1)}_{2,4}\\
0 & 0 & 0 & \mathcal B^{(2)}_{1,2} & \mathcal B^{(2)}_{1,3} & 0 & 0\\
0 & 0 & -\mathcal B^{(2)}_{1,2} & 0 & \mathcal B^{(2)}_{2,3} & 0 & 0\\
0 & 0 & -\mathcal B^{(2)}_{1,3} & -\mathcal B^{(2)}_{2,3} & 0 & 0 & 0\\
-\mathcal B^{(1)}_{1,3} & 0 & 0 & 0 & 0 & 0 & \mathcal B^{(1)}_{3,4}\\
0 & -\mathcal B^{(1)}_{2,4} & 0 & 0 & 0 & -\mathcal B^{(1)}_{3,4} & 0
\end{pmatrix}.
\]
Although the pairs $(1,6)$ and $(2,7)$ cross in $\widehat{\mathcal P}(\mathcal B^{(1)})$, no spectral pair in $\widehat{\mathcal P}(\mathcal B^{(1)})$ crosses any pair in $\widehat{\mathcal P}(\mathcal B^{(2)})$. Thus $\mathcal B^{(1)}$ and $\mathcal B^{(2)}$ are non-crossing. By Proposition~\ref{pro:V1K}, the $\tau$-function in~\eqref{eq:B1B2} therefore gives a regular BKP soliton solution.
\end{example}

\subsection{Discussion}

In this section, we obtained the Pfaffian $\tau$-function \eqref{eq:BKP-JBE} by a further degeneration of the Prym $M$-theta function for Hirota-type solutions. In this limit, terms containing two spectral pairs with a common index vanish, and the signs of the $B$-type cross-ratios give the pairing signs in the principal Pfaffian expansion. We expressed the phases and limiting Prym periods in terms of $\mathcal B$ and the spectral parameters, and used the same data to construct the vertex operator that generates
$\tau$. A product of these operators gives a regular BKP soliton when the coefficient matrices of its factors are TNNP and mutually non-crossing (Proposition~\ref{pro:V1K}).

The results of Sections~3 and~4 suggest the following questions.
\begin{enumerate}
\item \emph{Regularity and the soliton graph.}
In Example~\ref{ex:non-TNNP-regular}, fix the spectral parameters at $(4,3,2,1)$ and take $0<\lambda<1$. The convex relation among the phases shows that the negative term $-\lambda e^{\xi_2+\xi_4}$ is strictly smaller in absolute value than the largest of the first four terms for all $(t_{1}, t_{3}, t_{5})\in\mathbb{R}^3$. Setting $\mathcal{B}_{2,4}=0$ removes only this term and makes the coefficient matrix TNNP. Thus the original non-TNNP matrix and the resulting TNNP matrix give regular solutions with the same regions of dominance at each fixed $t_5$. The boundaries of these regions in the $(t_1,t_3)$-plane therefore give the same soliton graph. More generally, which principal Pfaffians can be negative while $\tau$ remains positive on $\mathbb{R}^3$? For fixed spectral parameters, can every soliton graph arising from a regular solution of the form~\eqref{eq:BKP-JBE} also be realized by a TNNP matrix?

\item \emph{Classification of asymptotic line solitons.}
Given $\mathcal B$ and the spectral parameters, which line solitons appear as $t_3\to+\infty$ and as $t_3\to-\infty$ at fixed $t_5$? For regular KP line solitons, a single permutation $\pi\in S_M$ records the index pairs occurring in the two limits $y\to\pm\infty$ (see, e.g.,~\cite{CK:08,CK:09}). In a future communication, we plan to use the Weyl group $W(D_M)$ of even signed permutations to classify the asymptotic line solitons of
the regular BKP solutions considered here.
\end{enumerate}

\section{Layered polygons and Pfaffian support for BKP solitons}\label{sec:5}

In this section, we return to the TNNP case and ask which terms occur in the BKP soliton expansion for a given coefficient matrix $\mathcal{B}$. Starting from the entries of $\mathcal{B}$, we use the four-point Wick relation to recover its nonzero principal Pfaffians along paths in weighted polygons. We then ask which families of even subsets can arise as Pfaffian supports and show that the support conditions from individual Wick identities are not sufficient for realizability.

\subsection{The four-point rule}\label{subsec:5.1}

For an even subset $I\subseteq[M]$, we write
\begin{equation}\label{eq:s5-coordinates}
p_I:=\operatorname{Pf}\left(\mathcal{B}_{\{I\}}^{\{I\}}\right),\qquad p_\varnothing=1,
\end{equation}
where the indices in $I$ are taken in increasing order. The TNNP condition gives $p_I\geq0$ for every even $I$, and the rank bound $\operatorname{rank}\mathcal B\leq2N$ implies $p_I=0$ whenever $|I|>2N$.
The Pfaffian support of $\mathcal B$ is the family of even index sets $I\subseteq[M]$ for which $p_I>0$.

For four indices $a<b<c<d$, the Pfaffian expansion gives
\begin{equation}\label{eq:s5-four-pf}
p_{abcd}:=p_{\{a,b,c,d\}}
=\mathcal{B}_{a,b}\mathcal{B}_{c,d}
-\mathcal{B}_{a,c}\mathcal{B}_{b,d}
+\mathcal{B}_{a,d}\mathcal{B}_{b,c}.
\end{equation}
As in Proposition~\ref{prop:two-pair-correspondence} and Example~\ref{ex:D6}, the non-crossing pairings $(ab)(cd)$ and $(ad)(bc)$ enter with a plus sign, and the crossing pairing $(ac)(bd)$ enters with a minus sign.

We now define a polygonal representation of $\mathcal B$.
\begin{definition}\label{def:s5-polygon}
For $M\geq 3$, a \emph{polygonal representation} of $\mathcal B$ consists of a convex $M$-gon with vertices labelled $1,\ldots,M$ in clockwise order, together with the segments joining all pairs of vertices. For $i<j$, the segment $ij$ is solid or dashed according as $\mathcal B_{i,j}>0$ or $\mathcal B_{i,j}=0$. For $M=2$, the representation consists of a single segment, with the same convention for solid and dashed segments.
\end{definition}

Notice that the solid segments are indexed by $\mathcal P(\mathcal B)$. With the vertices in this order, the sign of a pairing in the Pfaffian expansion is determined by the parity of the number of crossings among its segments (Proposition~\ref{prop:general-pair-correspondence}). For four vertices, the nonnegativity of $p_{abcd}$ imposes the following restriction.

\begin{proposition}[Four-point rule]\label{prop:s5-four-point}
Let $a<b<c<d$ be four vertex labels. If two adjacent sides of the quadrilateral with vertices $a,b,c,d$ are dashed, then at least one of its diagonals is dashed and $p_{abcd}=0$.
\end{proposition}

\begin{proof}
Each of the two non-crossing products in~\eqref{eq:s5-four-pf} contains a factor associated with one of the dashed sides and
therefore vanishes. It follows that
\[
0\leq p_{abcd}=-\mathcal B_{a,c}\mathcal B_{b,d}\leq0.
\]
Thus $p_{abcd}=0$, and at least one of $\mathcal B_{a,c}$ and $\mathcal B_{b,d}$ vanishes.
\end{proof}

\begin{figure}[H]
  \begin{minipage}[t]{1\linewidth}
  \centering
  \includegraphics[height=2.1cm,width=10cm]{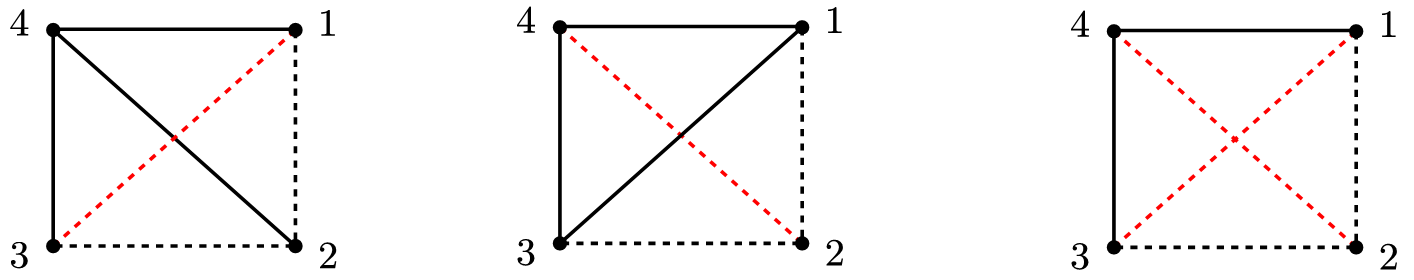}
  \caption{The three cases of the four-point rule for $M=4$.
  Black dashed sides denote prescribed zeros; red dashed diagonals
  illustrate the condition
  $\mathcal B_{1,3}\mathcal B_{2,4}=0$ imposed by the rule.}
  \label{fig:four-point-rule}
  \end{minipage}
  \end{figure}

For example, when $M=4$, if the sides $12$ and $23$ are dashed, then at least one of the diagonals $13$ and $24$ must be dashed, and $p_{1234}=0$. The three cases are illustrated in Figure~\ref{fig:four-point-rule}.

Since $p_{abcd}\geq0$, equation~\eqref{eq:s5-four-pf} shows that $\mathcal B_{a,c}\mathcal B_{b,d}>0$ implies
\begin{equation}\label{eq:s5-uncrossing}
 \mathcal B_{a,b}\mathcal B_{c,d}>0
 \qquad\text{or}\qquad
 \mathcal B_{a,d}\mathcal B_{b,c}>0.
\end{equation}
Thus, if two crossing segments are solid, at least one of the two non-crossing pairings of their endpoints consists of two solid segments.

\begin{remark}
If a pair of opposite sides consists of solid segments and at least one diagonal is dashed, then $p_{abcd}>0$ by~\eqref{eq:s5-four-pf}.
When all six segments on $\{a,b,c,d\}$ are solid, $p_{abcd}$ can be zero or positive, depending on the corresponding entries of $\mathcal B$. Thus the set of solid segments in the initial polygon does not in general determine the higher-order Pfaffian support.
\end{remark}

\subsection{The Wick relation and layered polygons}\label{subsec:5.2}

Let $S\subseteq[M]$ be an even subset, and let $a<b<c<d$ lie outside $S$. We set $Sij=S\cup\{i,j\}$ and $Sabcd=S\cup\{a,b,c,d\}$.
The principal Pfaffians satisfy the four-point Wick relation~\cite{Kn:96}:
\begin{equation}\label{eq:s5-wick}
p_Sp_{Sabcd}=p_{Sab}p_{Scd}-p_{Sac}p_{Sbd}+p_{Sad}p_{Sbc}.
\end{equation}
For $S=\varnothing$, this reduces to~\eqref{eq:s5-four-pf}.

\begin{remark}
For KP solitons associated with $\text{Gr}(2r,M)$, the maximal minors of a full-rank $2r\times M$ matrix $A$ give the Pl\"ucker coordinates $\Delta_I$ with $|I|=2r$, which satisfy the three-term relation~\cite{KW:13}
\[
 \Delta_{Sab}\Delta_{Scd}-\Delta_{Sac}\Delta_{Sbd}+\Delta_{Sad}\Delta_{Sbc}=0,
\]
where $|S|=2r-2$ and $a<b<c<d$ lie outside $S$. Real and regular KP solitons are classified in terms of the totally nonnegative Grassmannian~(see e.g. \cite{KW:13, KW:14}), whose positroid cells are indexed by Postnikov's $\Le$-diagrams~\cite{P:06}. For BKP solitons, the Wick relation~\eqref{eq:s5-wick} sets the same signed sum of Pfaffians of order $2r$ equal to $p_Sp_{Sabcd}$, coupling orders $2r-2$, $2r$, and $2r+2$. Under the TNNP condition, this relation gives the four-point rule on each layer and leads to the layered polygonal description constructed below.
\end{remark}

An even subset $S\subseteq[M]$ is called a \emph{positive background} if $p_S>0$. For such an $S$, set
$R_S:=[M]\setminus S$. Let $C^{(S)}$ be the skew-symmetric matrix of order $M-|S|$, with rows and columns indexed by $R_S$ in increasing order and upper triangular entries
\begin{equation}\label{eq:s5-edge-weights}
 c_{i,j}^{(S)}:=\frac{p_{Sij}}{p_S}\qquad\text{with}\qquad i<j,
\end{equation}
where $i,j\in R_S$. Dividing~\eqref{eq:s5-wick} by $p_S^2$ gives
\[
 \frac{p_{Sabcd}}{p_S}
 =c_{a,b}^{(S)}c_{c,d}^{(S)}
 -c_{a,c}^{(S)}c_{b,d}^{(S)}
 +c_{a,d}^{(S)}c_{b,c}^{(S)}.
\]
Since $c_{i,j}^{(S)}\geq0$ for $i<j$ and $p_{Sabcd}/p_S\geq0$, the same four-point rule holds for the normalized coefficients.

The following normalized Pfaffian identity follows from Tanner's identity as in Knuth~\cite[Eqs.~(2.3)--(2.5)]{Kn:96}.
\begin{lemma}\label{lem:s5-normalized}
Let $S$ be a positive background. For every even subset $T\subseteq R_S$, we have
\begin{equation}\label{eq:s5-normalized}
 \operatorname{Pf}\left((C^{(S)})_{\{T\}}^{\{T\}}\right)=\frac{p_{S\cup T}}{p_S}.
\end{equation}
In particular, $C^{(S)}$ is TNNP.
\end{lemma}

\begin{proof}
For $T=\{i_1<\cdots<i_{2r}\}$ with $r\ge 1$, Tanner's identity~\cite[Eq.~(1.0)]{Kn:96} gives
\[
\frac{p_{S\cup T}}{p_S}=\sum_{j=2}^{2r}(-1)^j c_{i_1,i_j}^{(S)}\frac{p_{S\cup(T\setminus\{i_1,i_j\})}}{p_S},
\]
where the signs from sorting the concatenated index sets into increasing order cancel on both sides. The ratios $p_{S\cup T}/p_S$ then satisfy the Pfaffian recurrence determined by $C^{(S)}$, with value $1$ for $T=\emptyset$. This proves~\eqref{eq:s5-normalized}.
\end{proof}

\begin{definition}\label{def:s5-background-polygon}
For a positive background $S$ with $|R_S|\geq2$, let $H_S(\mathcal B)$ denote a polygonal representation of
$C^{(S)}$, with vertices labelled clockwise by the elements of $R_S$ in increasing order and segment weights $c_{i,j}^{(S)}$ for $i<j$.
These polygons form a \emph{layered polygonal representation} of $\mathcal B$, and those with $|S|=2k-2$ form its \emph{$k$-th layer}.
\end{definition}

The first layer consists of $H_\varnothing(\mathcal B)$, the polygonal representation of Subsection~\ref{subsec:5.1} equipped with segment weights $c_{i,j}^{(\varnothing)}=\mathcal B_{i,j}$. When $|R_S|=2$, $H_S(\mathcal B)$ is a single segment. By Lemma~\ref{lem:s5-normalized}, the four-point rule applies to every polygon $H_S(\mathcal B)$.

\begin{proposition}\label{prop:s5-compatible}
Assume that $S$ is a positive background and let $i<j$ lie in $R_S$ with $c_{i,j}^{(S)}>0$. Then $Sij$ is a positive background. For $k<\ell$ in $R_{Sij}$, we have
\begin{equation}\label{eq:s5-update}
 c_{k,\ell}^{(Sij)}
 =\frac{\operatorname{Pf}
 \left((C^{(S)})_{\{Q\}}^{\{Q\}}\right)}
 {c_{i,j}^{(S)}}
 \qquad\text{with}\qquad Q=\{i,j,k,\ell\},
\end{equation}
where the rows and columns of the principal submatrix indexed by $Q$ are arranged in increasing order. More generally, for every even subset $T\subseteq R_S$
with $p_{S\cup T}>0$, we have
\begin{equation}\label{eq:s5-compatible}
 (C^{(S)})^{(T)}=C^{(S\cup T)},
\end{equation}
where $(C^{(S)})^{(T)}$ denotes the matrix obtained by applying~\eqref{eq:s5-edge-weights} to $C^{(S)}$ with background $T$.
\end{proposition}

\begin{proof}
The identity $p_{Sij}=p_Sc_{i,j}^{(S)}>0$ shows that $Sij$ is a positive background, and Lemma~\ref{lem:s5-normalized} gives
\[
 \frac{\operatorname{Pf}
 \left((C^{(S)})_{\{Q\}}^{\{Q\}}\right)}
 {c_{i,j}^{(S)}}
 =\frac{p_{S\cup Q}}{p_{Sij}}
 =c_{k,\ell}^{(Sij)}.
\]
For the general identity, let $T\subseteq R_S$ be even with $p_{S\cup T}>0$.
Equation~\eqref{eq:s5-normalized} shows that $T$ is a positive background for $C^{(S)}$.
For $k<\ell$ in $R_{S\cup T}$, the $(k,\ell)$-entry of $(C^{(S)})^{(T)}$ is
\[
 \frac{\operatorname{Pf}\left(
 (C^{(S)})_{\{T\cup\{k,\ell\}\}}^{\{T\cup\{k,\ell\}\}}
 \right)}
 {\operatorname{Pf}\left(
 (C^{(S)})_{\{T\}}^{\{T\}}
 \right)}
 =\frac{p_{S\cup T\cup\{k,\ell\}}}{p_{S\cup T}}
 =c_{k,\ell}^{(S\cup T)}.
\]
This proves~\eqref{eq:s5-compatible}.
\end{proof}

For $i<j<k<\ell$ in $R_S$ with $c_{i,j}^{(S)}>0$, \eqref{eq:s5-update} can be written as
\begin{equation}\label{eq:s5-four-point-update}
 c_{k,\ell}^{(Sij)}=\frac{c_{i,j}^{(S)}c_{k,\ell}^{(S)}-c_{i,k}^{(S)}c_{j,\ell}^{(S)}+c_{i,\ell}^{(S)}c_{j,k}^{(S)}}
 {c_{i,j}^{(S)}}.
\end{equation}
After normalization by the positive weight $c_{i,j}^{(S)}$, the signed pairing sum on these four vertices of $H_S(\mathcal B)$ becomes the weight of the segment $k\ell$ in $H_{Sij}(\mathcal B)$.
If this signed sum vanishes, the segment $k\ell$ is dashed in $H_{Sij}(\mathcal B)$, even when all six segments on the four vertices are solid in $H_S(\mathcal B)$.

Choosing a solid segment $ij$ of $H_S(\mathcal B)$ defines a transition $S\longrightarrow Sij$.
After deleting the vertices $i,j$ and assigning the remaining segments the weights in~\eqref{eq:s5-update}, we obtain $H_{Sij}(\mathcal B)$ in the next layer, provided that at least two vertices remain.
Proposition~\ref{prop:s5-compatible} ensures that the resulting normalized matrix depends only on the final background.

Starting from the segment weights $\mathcal B_{i,j}$ of $H_\varnothing(\mathcal B)$, we use~\eqref{eq:s5-update} to compute the weights along each chain of transitions.
For a given TNNP matrix $\mathcal{B}$, the following theorem identifies its Pfaffian support by reachability from $\emptyset$ and gives a product formula for each nonzero principal Pfaffian.
\begin{theorem}\label{thm:s5-recovery}
Let $I\subseteq[M]$ be an even subset with $|I|=2r$. Then $p_I>0$ \emph{if and only if} there is a chain of transitions
\[
 \varnothing=S_0\longrightarrow S_{1}\longrightarrow\cdots\longrightarrow S_r=I,
\]
where $S_\nu=S_{\nu-1}\cup\{i_\nu,j_\nu\}$ with $i_\nu<j_\nu$. Along any such chain,
\begin{equation}\label{eq:s5-product}
 p_I=\prod_{\nu=1}^r c_{i_\nu,j_\nu}^{(S_{\nu-1})},
\end{equation}
where the empty product is $1$. If $p_I=0$ and $I=Sij$ for a positive background $S$, the segment $ij$ in $H_S(\mathcal B)$ is dashed. If there is no such positive
background, then $p_{I\setminus\{i,j\}}=0$ for every $i<j$ in $I$.
\end{theorem}

\begin{proof}
Along a chain from $\varnothing$ to $I$, the transition weights $c_{i_\nu,j_\nu}^{(S_{\nu-1})}=p_{S_\nu}/p_{S_{\nu-1}}$
are positive by the definition of a transition and~\eqref{eq:s5-edge-weights}. Their product telescopes to $p_I$ since $p_\varnothing=1$, proving~\eqref{eq:s5-product}
and showing that $p_I>0$.

Conversely, suppose that $p_I>0$. We proceed by induction on $|I|$, taking the chain of length zero for $I=\varnothing$.
For $I=\{a_1<\cdots<a_{2r}\}$ with $r\geq1$, expansion along the first row gives
\[
p_I=\sum_{\nu=2}^{2r}(-1)^\nu\mathcal B_{a_1,a_\nu}\,p_{I\setminus\{a_1,a_\nu\}}.
\]
At least one product on the right is nonzero. For such a $\nu$, the set $S=I\setminus\{a_1,a_\nu\}$ has $p_S>0$, since $p_S$ is a nonzero factor and all principal Pfaffians are nonnegative. The chain to $S$ given by the induction hypothesis extends to $I$ through the segment $a_1a_\nu$ of weight
$c_{a_1,a_\nu}^{(S)}=p_I/p_S>0$. Finally, if $p_I=0$ and $I=Sij$ for a positive background $S$, the segment $ij$ is dashed because $c_{i,j}^{(S)}=p_I/p_S=0$. If no such background exists, every $p_{I\setminus\{i,j\}}$ with $i<j$ in $I$ is zero by nonnegativity.
\end{proof}

Since $K_{i,j}>0$ for $i<j$ under the spectral ordering of Corollary~\ref{cor:BKP-regularity}, the nonzero terms in~\eqref{eq:BKP-tau-expansion} are precisely those indexed by even sets $I$ reachable from $\varnothing$. Each such term can be made uniquely dominant by varying the first $M$ odd time variables independently, as in the proof of Proposition~\ref{prop:BKP-odd-time-positivity}. For the three times $(t_1,t_3,t_5)\in\mathbb{R}^3$ of the BKP equation, however, a term indexed by a reachable set may remain strictly smaller than the largest of the other terms everywhere; see the TNNP specialization following Example~\ref{ex:non-TNNP-regular}.
\begin{remark}
An even set $I$ with $p_I>0$ may contain an even subset $S$ with $p_S=0$.
In this case, Theorem~\ref{thm:s5-recovery} guarantees a chain of positive backgrounds from $\varnothing$ to $I$ that avoids $S$, along which $p_I$ is recovered by~\eqref{eq:s5-product} (see Example~\ref{ex:s5-complete} below).
\end{remark}

\begin{example}\label{ex:s5-complete}
Let $N=3$ and $M=6$, and assume that the skew-symmetric coefficient matrix $\mathcal B$ is TNNP and that
\[
 \mathcal B_{1,2}=\mathcal B_{1,3}=\mathcal B_{2,3}=0.
\]
Assume further that
\[
\mathcal B_{1,4}>0,\qquad\mathcal B_{2,5}>0,\qquad\mathcal B_{3,6}>0.
\]
We use $\{1,4\}$, $\{2,5\}$, and $\{3,6\}$ as positive backgrounds in the second layer.

Since these three pairs partition $[6]=\{1,2,3,4,5,6\}$, every four-element subset $I\subseteq[6]$ contains at least one of them.
For such a background $S\subset I$, the segment $ij$ with $I=Sij$ and $i<j$ has weight $p_I/p_S$ in $H_S(\mathcal B)$.
Thus the three polygons $H_{14}(\mathcal B)$, $H_{25}(\mathcal B)$, and $H_{36}(\mathcal B)$ represent all fifteen four-index Pfaffians. Table~\ref{tab:s5-complete}
lists each one with a choice of background $S$ and segment $ij$.
\begin{table}[htbp]
\centering
\renewcommand{\arraystretch}{1.15}
\begin{tabular}{cccl}
\hline
$S$ & $ij$ & $I=Sij$ & $p_I$\\
\hline
$14$&$23$&$1234$&$0$\\
$14$&$25$&$1245$&
$\mathcal B_{1,5}\mathcal B_{2,4}
-\mathcal B_{1,4}\mathcal B_{2,5}$\\
$14$&$26$&$1246$&
$\mathcal B_{1,6}\mathcal B_{2,4}
-\mathcal B_{1,4}\mathcal B_{2,6}$\\
$14$&$35$&$1345$&
$\mathcal B_{1,5}\mathcal B_{3,4}
-\mathcal B_{1,4}\mathcal B_{3,5}$\\
$14$&$36$&$1346$&
$\mathcal B_{1,6}\mathcal B_{3,4}
-\mathcal B_{1,4}\mathcal B_{3,6}$\\
$14$&$56$&$1456$&
$\mathcal B_{1,4}\mathcal B_{5,6}
-\mathcal B_{1,5}\mathcal B_{4,6}
+\mathcal B_{1,6}\mathcal B_{4,5}$\\
\hline
$25$&$13$&$1235$&$0$\\
$25$&$16$&$1256$&
$\mathcal B_{1,6}\mathcal B_{2,5}
-\mathcal B_{1,5}\mathcal B_{2,6}$\\
$25$&$34$&$2345$&
$\mathcal B_{2,5}\mathcal B_{3,4}
-\mathcal B_{2,4}\mathcal B_{3,5}$\\
$25$&$36$&$2356$&
$\mathcal B_{2,6}\mathcal B_{3,5}
-\mathcal B_{2,5}\mathcal B_{3,6}$\\
$25$&$46$&$2456$&
$\mathcal B_{2,4}\mathcal B_{5,6}
-\mathcal B_{2,5}\mathcal B_{4,6}
+\mathcal B_{2,6}\mathcal B_{4,5}$\\
\hline
$36$&$12$&$1236$&$0$\\
$36$&$15$&$1356$&
$\mathcal B_{1,6}\mathcal B_{3,5}
-\mathcal B_{1,5}\mathcal B_{3,6}$\\
$36$&$24$&$2346$&
$\mathcal B_{2,6}\mathcal B_{3,4}
-\mathcal B_{2,4}\mathcal B_{3,6}$\\
$36$&$45$&$3456$&
$\mathcal B_{3,4}\mathcal B_{5,6}
-\mathcal B_{3,5}\mathcal B_{4,6}
+\mathcal B_{3,6}\mathcal B_{4,5}$\\
\hline
\end{tabular}
\caption{Four-index Pfaffians grouped by the selected positive backgrounds.}
\label{tab:s5-complete}
\end{table}

For a concrete realization of these layers, take $\mu\geq0$ and set
\begin{equation}\label{eq:s5-example-matrix}
 \mathcal B=\mathcal B(\mu)=
 \begin{pmatrix}
 0&0&0&1&1&1\\
 0&0&0&3&2&1\\
 0&0&0&3+3\mu&2+\mu&1\\
 -1&-3&-3-3\mu&0&1&3\\
 -1&-2&-2-\mu&-1&0&2\\
 -1&-1&-1&-3&-2&0
 \end{pmatrix}.
\end{equation}
The two- and four-index Pfaffians are nonnegative, with $p_{14}=p_{1245}=1$.
For the branch with $S_1=\{1,4\}$, choosing the solid segment $25$ in $H_{14}(\mathcal B)$ defines the transition $S_1\longrightarrow S_2=\{1,2,4,5\}$.
The Wick relation~\eqref{eq:s5-wick} with $S_{1}=\{1,4\}$ gives the weight of the remaining segment $36$ in the third-layer polygon $H_{1245}(\mathcal B)$ as
\begin{equation}\label{eq:s5-example-sixth}
 c_{3,6}^{(1245)}=\frac{-p_{1245}p_{1346}+p_{1246}p_{1345}}{p_{14}p_{1245}}=\mu,
\end{equation}
where $p_{1234}=0$. It follows that $p_{123456}=p_{1245}c_{3,6}^{(1245)}=\mu$, completing the verification that $\mathcal B(\mu)$ is TNNP.

The sets of solid segments in $H_\varnothing(\mathcal B)$ and $H_{14}(\mathcal B)$ are independent of $\mu$. In $H_{1245}(\mathcal B)$, the segment $36$ has weight $\mu$, so it is dashed at $\mu=0$ and solid for $\mu>0$. The two branches in Figure~\ref{fig:layer} with $S_1=\{1,4\}$ and $S_1=\{2,5\}$ have successive weights $1,1$ and $2,\tfrac12$, respectively; both products equal $p_{1245}=1$, and the two branches reach the same background $S_2$ and give the same normalized matrix $C^{(1245)}$ by Proposition~\ref{prop:s5-compatible}.

For every $\mu\geq0$, all six segments with endpoints in $\{1,4,5,6\}$ are solid in the initial polygon. In $H_{14}(\mathcal B)$, the segment $56$ is dashed because the three pairing contributions cancel in
\[
 p_{1456}=2-3+1=0.
\]
For $\mu>0$, the chain
\[
\varnothing\longrightarrow\{1,4\}\longrightarrow\{1,2,4,5\}\longrightarrow[6]
\]
has successive weights $1$, $1$, and $\mu$, so it recovers $p_{123456}=\mu$ by~\eqref{eq:s5-product}. This chain avoids
the set $\{1,4,5,6\}$, whose Pfaffian vanishes.

The changes in the second-layer supports are governed by $p_{2345}=p_{2346}=3\mu$ and $p_{2356}=\mu$.
At $\mu=0$, the adjacent sides $13$ and $34$ of $H_{25}(\mathcal B)$ are dashed, while the diagonal $14$ is solid.
The four-point rule then forces the diagonal $36$ to be dashed and gives
$\operatorname{Pf}(C^{(25)})=p_{123456}/p_{25}=0$,
consistent with the dashed segment $36$ in $H_{1245}(\mathcal B)$.
The segments $24$ and $25$ in $H_{36}(\mathcal B)$ are also dashed, since $p_{2346}=p_{2356}=0$.
At $\mu=1$, the three four-index Pfaffians are positive, and $p_{123456}=1$ is represented by the solid segment $36$ in $H_{1245}(\mathcal B)$.
\begin{figure}[H]
  \begin{minipage}[t]{1\linewidth}
  \centering
  \includegraphics[width=15cm]{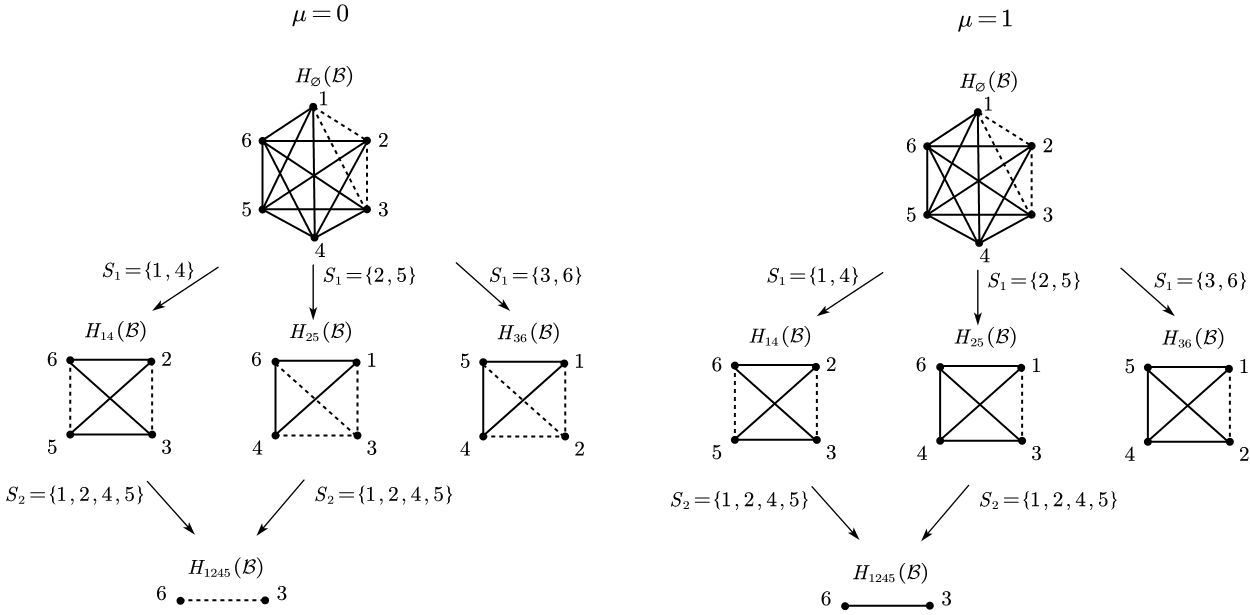}
  \caption{Layered polygonal representations for $\mu=0$ and $\mu=1$.}\label{fig:layer}
  \end{minipage}
  \end{figure}
The selected polygonal representations encode all principal Pfaffians of orders $2$, $4$, and $6$, and the convention $p_\varnothing=1$ completes the description of all $32$ even-index Pfaffians, including zeros.
\end{example}

\subsection{Realizability of Pfaffian supports}
\label{subsec:s5-support}

We now ask which families of even subsets of $[M]$ can occur as the Pfaffian support of a TNNP matrix. Let $X,Y\subseteq[M]$ be odd subsets, and list the elements of their symmetric difference $X\triangle Y$ as $d_1<\cdots<d_m$. For each $k$, moving $d_k$ between $X$ and $Y$ produces the even sets $X\triangle\{d_k\}$ and $Y\triangle\{d_k\}$; set $P_k:=p_{X\triangle\{d_k\}}p_{Y\triangle\{d_k\}}$. Using Wenzel's Wick identity~\cite[Proposition~2.3]{Wen:93}
in the form given by Knuth~\cite[Eq.~(5.0)]{Kn:96}, with the Pfaffian indices taken in increasing order as in \eqref{eq:s5-coordinates}, we have
\[
\sum_{\substack{1\le k\le m\\ k\ \mathrm{odd}}}P_k
=
\sum_{\substack{1\le k\le m\\ k\ \mathrm{even}}}P_k.
\]
When $m=4$ and $|X\cap Y|$ is even, this reduces to the four-point Wick relation~\eqref{eq:s5-wick} with $S=X\cap Y$. For a TNNP matrix, every term $P_k$ is nonnegative. Thus either both sides contain a product whose two index sets lie in the Pfaffian support, or neither side does. This gives a necessary condition on the support for every pair of odd subsets $X,Y\subseteq[M]$.

\begin{proposition}\label{prop:s5-wick-obstruction}
The support condition above is not sufficient for realizability as the Pfaffian support of a TNNP matrix. A counterexample is the family $\mathcal S$ of all even subsets of $[6]$ except
\[
\{1,6\},\quad \{2,4\},\quad \{3,4\},\quad
\{1,2,3,5\},\quad \{1,2,3,6\},\quad
\{2,4,5,6\},\quad \{3,4,5,6\}.
\]
\end{proposition}

\begin{proof}
The Wick identity is symmetric in $X$ and $Y$. Both sums are empty when $m=0$, and the two products coincide when $m=2$. Among unordered pairs $\{X,Y\}$ of distinct odd subsets of $[6]$, there are $240$ with $m=4$ and $16$ with $m=6$. For each pair, retain a product $P_k$ if both of its index sets belong to $\mathcal S$. The table counts these unordered pairs according to the numbers of retained products on the two sides, with the smaller count listed first.
\[
\begin{array}{c|rrrr}
m & (1,1) & (1,2) & (2,2) & (2,3) \\ \hline
4 & 128 & 104 & 8 & 0 \\
6 &   4 &   4 & 6 & 2
\end{array}
\]
In all $256$ cases, both sides contain a retained product. Thus $\mathcal S$ satisfies the support condition for every pair of odd subsets of $[6]$.

Suppose now that a real skew-symmetric matrix satisfies $p_I\neq 0$ if and only if $I\in\mathcal S$. Since $\{4,6\}\in\mathcal S$, we may set $r:=p_{45}/p_{46}$. Expanding $p_{2456}=p_{3456}=0$ and using $p_{24}=p_{34}=0$, we obtain
\[
p_{25}=rp_{26},
\qquad
p_{35}=rp_{36}.
\]
Substituting these relations into the expansion of $p_{1235}$ and
using $p_{16}=0$, we have
\[
p_{1235}
= r\bigl(p_{12}p_{36}-p_{13}p_{26}\bigr)+p_{15}p_{23}
= r p_{1236}+p_{15}p_{23}.
\]
Since $p_{1236}=0$ and $p_{15}p_{23}\neq 0$, this gives $p_{1235}\neq 0$, contradicting $p_{1235}=0$. Thus no real skew-symmetric matrix has nonzero principal Pfaffians precisely on $\mathcal S$, and in particular no TNNP matrix has Pfaffian support $\mathcal S$.
\end{proof}

Up to relabeling and twisting, the set system $([6],\mathcal{S})$ is the delta-matroid $D_2$ of Noble and Williams~\cite[Theorem~3.1]{NW:26}. Indeed, relabeling the sets of $D_2$ by the permutation $\sigma$ with 
\[
(\sigma(1),\ldots,\sigma(6))=(2,3,5,6,1,4)
\]
and taking their symmetric differences with $\{1,2\}$ gives $\mathcal{S}$. Thus $\mathcal{S}$ has no skew-symmetric representation over any field. With respect to the order $1<\cdots<6$, it satisfies every individual Wick support test above. The common ratio in the proof shows why a criterion for realizability must also account for compatibility among Wick identities.

\bigskip
\noindent
{\bf Acknowledgements.}

We thank Yuji Kodama for valuable discussions and helpful suggestions.
S.H. is grateful to Nagoya University for its hospitality during his
visit, which was supported by the Yuji Kodama Scholarship at Shandong
University of Science and Technology. C.L. acknowledges support from
the National Natural Science Foundation of China (Grant No.~12671299).

 \bigskip
 \noindent
 {\bf Declarations.}
\begin{itemize}
\item \textbf{Data availability.}
Data sharing is not applicable to this article as no datasets were generated or analyzed during the current study.

\item \textbf{Competing interests.}
The authors declare no competing interests.

\item \textbf{Use of AI tools.}
While establishing the connection between degenerate Prym theta functions and Pfaffian formulas for BKP solitons, we also pursued two questions motivated by KP theory. We asked whether Pfaffian nonnegativity is necessary for $\tau(t_1,t_3,t_5)>0$ to hold for all $(t_1,t_3,t_5)\in\mathbb{R}^3$ and whether BKP Pfaffian supports admit a combinatorial description analogous to that provided by $\Le$-diagrams. We used Claude and Gemini to explore these questions; they helped formulate Proposition~\ref{prop:BKP-odd-time-positivity} and develop its proof, as well as construct and check the counterexamples in Example~\ref{ex:non-TNNP-regular} and Proposition~\ref{prop:s5-wick-obstruction}. ChatGPT (GPT-6.1, GPT-6.2) was used to check the positivity estimate in Example~\ref{ex:non-TNNP-regular} and the enumeration of Wick support tests in the proof of Proposition~\ref{prop:s5-wick-obstruction}, and to revise the exposition.

The authors independently verified all mathematical arguments, computations, and references in the final manuscript and take full responsibility for its contents.
\end{itemize}


\raggedright


\end{document}